\documentclass[11pt,a4paper]{article}
\usepackage[utf8]{inputenc}
\usepackage[T1]{fontenc}
\usepackage{mathptmx}
\usepackage{amsmath,amssymb,amsthm,mathtools}
\usepackage{booktabs}
\usepackage{graphicx}
\usepackage[margin=2.5cm]{geometry}
\usepackage[hidelinks]{hyperref}
\usepackage{enumitem}
\usepackage{authblk}
\usepackage{microtype}
\newtheorem{proposition}{Proposition}
\newtheorem{corollaire}{Corollary}
\newtheorem{observation}{Observation}

\theoremstyle{remark}
\newtheorem{remarque}{Remark}

\newcommand{\ii}{\mathrm{i}}
\newcommand{\ee}{\mathrm{e}}
\newcommand{\Rm}{R^{(m)}}
\newcommand{\Mz}{M_0}

\title{When Asymmetry Raises the Delay Threshold:\\
Hopf Instability of a Balanced Directed Feedback\\
with Non-Commuting Diffusion}
\author[1]{Hocine Ahmed\thanks{Corresponding author. \texttt{ah.hocine@univ-chlef.dz}}}
\author[1]{Medani Mohamed\thanks{\texttt{m.medani@univ-chlef.dz}}}
\author[1]{Benarous Mohamed\thanks{\texttt{m.benarous@univ-chlef.dz}}}

\affil[1]{Laboratory for Theoretical Physics and Material Physics, Faculty of Exact Sciences and Informatics, Department of Physics, Hassiba Benbouali University, Chlef, 02000, Algeria}
\date{}

\begin{document}
\maketitle

\begin{abstract}
We study the stability of the uniform equilibrium of the load-balancing model
\begin{equation*}
\dot\rho(t)=s_0\mathbf 1-\mu(\rho(t))-gL_0\rho(t)-\eta R\rho(t-\tau)+\xi(t),
\end{equation*}
where $\rho$ is the vector of node loads, $s_0$ the injection rate, $\mathbf 1$ the all-ones vector, $\mu$ the service law, $L_0$ the Laplacian of the undirected network (diffusion strength $g$), $R$ a balanced directed Laplacian (feedback gain $\eta$, delay $\tau$), and $\xi$ noise. For three nodes with non-commuting $L_0$ and $R$, an explicit quartic polynomial in $\omega^2$ gives the frequencies $\omega$ of the imaginary-axis roots (apart from a degenerate case), the crossing being transverse at each simple positive root; the thresholds agree with independent pseudospectral computations. Near symmetric feedback, asymmetry lowers the critical (Hopf) delay $\tau_c$ for weak diffusion but raises it for sufficiently strong diffusion, the slope changing sign at $\chi+g=a^\star\eta$, where $\chi$ is the linearized service rate and $a^\star\simeq1.0747$ is a dimensionless constant. Near a simple transverse threshold, the variance and the spectral peak of the noise-excited critical mode diverge as $(\tau_c-\tau)^{-1}$ and $(\tau_c-\tau)^{-2}$, respectively, within a linear Gaussian approximation, while the zero-frequency spectral density stays finite. These results are specific to the network family considered.

\end{abstract}

\section{Introduction}

The stability of dynamical systems defined on networks is a fundamental issue in many areas of physics, engineering and complex systems. In transport, load redistribution and flow regulation processes, the local dynamics of individual nodes are closely linked to the network structure and to the interaction mechanisms between its components. The stability of the collective state therefore depends not only on the intrinsic properties of each node, but also on how physical interactions and control mechanisms combine at the network level. The master stability function introduced by Pecora and Carroll and the framework of consensus in networked multi-agent systems provide two classical approaches for relating collective stability to the spectral properties of network coupling operators \cite{pecora1998,olfati2007}.

A particularly interesting situation arises in centrally controlled communication networks, especially Software-Defined Networking (SDN) architectures \cite{kreutz2015}. In such systems, a centralized controller monitors the state of the network, determines a traffic redistribution strategy and sends updated forwarding rules to the network devices. This control loop inevitably introduces a delay associated with measurement, information processing, decision-making and rule installation. Such a delay can significantly alter the stability of the nominal operating state and may lead to oscillations once it exceeds a critical value. Mathematically, this loss of stability is generally associated with a pair of characteristic roots crossing the imaginary axis, a phenomenon corresponding to a Hopf bifurcation under appropriate conditions.

The stability of systems with delayed feedback has been extensively studied. In the field of congestion control, Kelly, Maulloo and Tan \cite{kelly1998} investigated the stability of rate-control algorithms, while Johari and Tan \cite{johari2001} and Massoulié \cite{massoulie2002} examined the effects of delays in network control models. The work of Low, Paganini and Doyle \cite{low2002} provides an overview of the main approaches to congestion control. More generally, the theory of delay differential equations provides the mathematical tools needed to investigate these systems \cite{hale1993,diekmann1995,kuang1993,gu2005,michiels2014,sipahi2011}. The imaginary-axis crossing criteria developed, in particular, by Cooke and van den Driessche \cite{cooke1986}, together with delay-decomposition methods and stability crossing curves \cite{breda2005,matsunaga2008,nishiguchi2016}, make it possible to characterize instability thresholds. The Rekasius substitution \cite{rekasius1980} is another classical tool for analyzing certain characteristic equations involving delays.

In the context of networks, consensus and stability under delayed communication have also received considerable attention. Olfati-Saber and Murray \cite{olfati2004,olfati2007} established stability conditions for undirected networks, while Bliman and Ferrari-Trecate \cite{bliman2008} considered different delay configurations in consensus problems. Münz et al. \cite{munz2010} investigated the robustness of consensus with respect to communication delays. Other studies have shown that network topology and the nature of the interactions can substantially affect the stability properties of coupled systems \cite{atay2006,atay2010,flunkert2010}. These results provide the theoretical background for studying delayed feedback mechanisms on networks. More recent works have determined critical delays for consensus protocols with task strategies \cite{chen2023}, shown that delay-induced Hopf bifurcations persist for asymmetric (non-symmetric) dispersion matrices \cite{huang2021}, and developed a geometric approach to the stability of delay systems on asymmetric networks \cite{zhou2024}. In these studies, the spectrum of a single coupling operator determines the instability; to our knowledge, the combination of an instantaneous symmetric diffusion and a delayed directed feedback whose operators do not commute, and its effect on the critical delay, has not been analyzed in detail. This is the gap addressed here.

However, a particular difficulty arises when two redistribution mechanisms act simultaneously. The first consists of local physical exchanges between nodes, modeled by instantaneous diffusion associated with a symmetric Laplacian. The second represents a redistribution commanded by a centralized controller and is characterized by directed, delayed coupling. These two mechanisms are not necessarily associated with the same spectral operator. In particular, the physical Laplacian and the directed feedback operator need not commute. In that case, they generally do not share a common eigenbasis, and the standard decomposition of the problem into independent modes is no longer directly applicable. This situation leads to the central question addressed in this work: \emph{how does instantaneous physical diffusion modify the influence of directed asymmetry in delayed feedback on the stability threshold of a network?} More specifically, does the reduction of the critical delay observed as feedback asymmetry increases in the absence of instantaneous diffusion remain valid in general, or can this effect be reversed when the two redistribution mechanisms interact in a non-commuting manner?

This question is important because the asymmetry of a directed operator cannot be characterized solely by the growth of the modulus of its eigenvalues. Their complex arguments also enter the conditions governing crossings of the imaginary axis. When instantaneous dynamics and delayed feedback are present simultaneously, their interaction can modify both the critical frequency and the delay at which the first instability occurs. It is therefore necessary to investigate the spectral properties of the two operators jointly rather than considering their effects separately. To isolate this mechanism, we consider a minimal three-node model consisting of an undirected physical chain and a balanced directed feedback. This choice makes it possible to study explicitly the non-commutation between the two Laplacians while retaining a semi-analytical characterization of the Hopf threshold. Indeed, within the space of perturbations that preserve the total load, which has dimension \(N-1\), the two-node case cannot exhibit non-commuting modal coupling, since the projected operators are necessarily scalar. The three-node network is therefore the minimal configuration in which the mechanism under investigation can arise.

The main objective of this work is to determine the conditions under which directed feedback asymmetry modifies the critical delay, while taking instantaneous diffusion into account. We proceed in two stages. We first examine the case in which instantaneous diffusion is negligible. The factorization of the characteristic determinant then provides an explicit condition for the Hopf threshold in terms of the modulus and argument of the eigenvalues of the directed Laplacian. This analysis serves as a reference case for identifying the specific role of spectral asymmetry.

We then turn to the non-commuting case, in which physical diffusion and directed feedback act simultaneously. For the particular three-node feedback family considered here, the characteristic equation can be reduced to a polynomial of degree two in the complex variable associated with the delay. Eliminating this variable leads to a polynomial of degree four in \(\omega^2\), whose positive real roots determine the possible frequencies at which the characteristic roots cross the imaginary axis. This formulation provides a semi-analytical method for computing the critical threshold. Its results are compared with those obtained from an independent pseudo-spectral discretization of the delay differential equation \cite{breda2005}.

The main result concerns a change in the sign of the influence of asymmetry on the first Hopf threshold. Unlike the zero-diffusion case, where increasing asymmetry decreases the critical delay within the family considered, this behavior does not persist for all values of the instantaneous diffusion strength. A perturbative analysis around symmetric feedback shows that the slope of the critical threshold with respect to the square of the asymmetry parameter changes sign when
\[
\chi+g=a_\star\eta,
\]
where \(\chi=\mu'(\rho_0)\) is the linearized local service rate, \(g\) the diffusion strength, \(\eta\) the feedback gain (all defined in Section~\ref{sec:modele}), and \(a_\star\simeq 1.0747\) is the value obtained from the unique zero of an explicit transcendental function (Proposition~\ref{prop:local}). For the parameter values \(\chi=0.2\) and \(\eta=0.5\), this condition corresponds to \(g_\star\simeq 0.3374\). We also investigate the influence of the argument of the eigenvalues at fixed spectral modulus, in order to distinguish the effect of circulation from that associated with an increase in the spectral modulus.

We also examine stochastic fluctuations near the Hopf threshold. Within the linear Gaussian approximation, we characterize the divergence of the variance of the critical mode and the height of the spectral peak, while distinguishing these behaviors from the power spectral density at zero frequency. The analysis is first developed for the decoupled case and then extended to the non-commuting case through a biorthogonal expansion of the critical mode. These results build on earlier studies of noisy precursors of instability \cite{wiesenfeld1985,longtin1990,scheffer2009}.

It is important to emphasize that the results concerning the reversal of the asymmetry effect and the condition \(\chi+g=a_\star\eta\) are established for the particular family of balanced three-node feedback networks considered here. They should not be interpreted as a universal criterion applicable to all directed graphs. Similarly, the model assumes a constant delay and does not account for nonlinear effects beyond the bifurcation or for the possible saturation of oscillations. The connection with SDN networks provides the physical motivation for the model, but identifying and experimentally validating an effective feedback operator from an actual routing policy remains beyond the scope of the present work.

The remainder of the paper is organized as follows. Section~\ref{sec:modele} introduces the physical network model, the conservation mechanisms, the directed delayed feedback and the linearization around the uniform equilibrium. Section~\ref{sec:red} investigates stability in the absence of instantaneous diffusion and establishes explicit conditions for the first Hopf threshold. Section~\ref{sec:trois} addresses the non-commuting three-node case and develops the semi-analytical characterization of the critical threshold and its dependence on asymmetry. Section~\ref{sec:fluct} analyzes stochastic fluctuations near the instability threshold. Finally, Section~\ref{sec:sdn} discusses possible implications for adaptive networks, followed by the limitations and the conclusion. Appendix~\ref{app:coef} gives the full coefficients of the quartic, while Appendix~\ref{app:num} provides the numerical details.

\section{Physical Model and Dynamical Formulation}\label{sec:modele}

\subsection{Physical Network, Loads, and Conservation}

We consider a connected, undirected physical network $G=(V,E)$ with vertex set $V$ and edge set $E$, consisting of $N=|V|$ nodes and $M=|E|$ edges. The oriented incidence matrix of the graph is denoted by $B\in\mathbb{R}^{N\times M}$. Although the edges are assigned orientations to define this matrix, the physical network itself remains undirected; the choice of orientation is purely conventional.

The network dynamics are described in terms of the load vector
\[
\rho(t)=(\rho_1(t),\ldots,\rho_N(t))^\top,
\]
where $\rho_i(t)$ represents the load at node $i$ at time $t$. Each node receives a uniform external injection at a rate $s_0>0$, while the term $\mu(\rho)$ represents the local service rate, defined as
\[
\mu(\rho)=
\big(\mu(\rho_1),\ldots,\mu(\rho_N)\big)^\top.
\]

Physical exchanges between nodes are described by the internal flow vector
\[
f(t)=(f_1(t),\ldots,f_M(t))^\top.
\]
The load balance at the network level is then governed by
\begin{equation}
\dot{\rho}(t)
=s_0\mathbf{1}-\mu(\rho(t))-Bf(t)+\xi(t),
\label{eq:physical}
\end{equation}
where $\mathbf{1}\in\mathbb{R}^N$ denotes the vector whose components are all equal to one, and $\xi(t)$ represents stochastic fluctuations associated with physical exchanges.

The Laplacian matrix of the physical network is defined by
\[
L=BG_EB^\top,
\qquad
G_E=\operatorname{diag}(g_e),
\qquad g_e>0.
\]
It is symmetric and positive semidefinite, and satisfies
\[
L\mathbf{1}=0.
\]

Throughout this work, we consider edges with uniform weights and denote by $L_0$ the unweighted Laplacian of the network. The scale of the physical weights is then absorbed into the parameter $g>0$, so that
\[
L=gL_0.
\]

We adopt an instantaneous diffusive constitutive law for the physical flows:
\[
f(t)=gB^\top\rho(t).
\]
It follows that
\[
Bf(t)=gBB^\top\rho(t)=gL_0\rho(t).
\]

The term $gL_0\rho(t)$ therefore describes local physical exchanges between nodes. These exchanges tend to reduce load differences between neighboring nodes while preserving the total network load, since
\[
\mathbf{1}^\top Bf(t)=0.
\]

Equation~\eqref{eq:physical} thus provides the reference physical model before introducing the redistribution mechanism controlled by the network controller.

\subsection{Introduction of Directed Delayed Feedback}\label{sec:retro}

We now introduce an additional redistribution mechanism implemented by a centralized controller. Unlike the physical exchanges described above, this redistribution is determined from previously measured information and may follow a directed structure.

More specifically, the controller uses the load measured at node $i$ at time $t-\tau$ to determine a transfer towards another node $j$. The commanded flow is assumed to be proportional to the measured load:
\[
F_{i\rightarrow j}(t)
=\eta a_{ji}\rho_i(t-\tau),
\qquad a_{ji}\geq0,
\]
where $\eta>0$ represents the intensity of the redistribution mechanism and $\tau\geq0$ is the overall delay associated with measurement, information processing, decision-making and the installation of redistribution rules.

The directed nature of this mechanism means that the coefficients associated with transfers from $i$ to $j$ and from $j$ to $i$ are not necessarily equal.

To represent these transfers, we introduce a real matrix $R$, defined by
\[
R_{ij}=-a_{ij},\qquad i\neq j,
\]
and
\[
R_{ii}=\sum_{j\neq i}a_{ji}.
\]

The net balance of the transfers commanded by the controller can then be written as
\[
-\eta R\rho(t-\tau).
\]

The matrix $R$ is a balanced directed Laplacian when it satisfies
\begin{equation}
R\mathbf{1}=0,
\qquad
\mathbf{1}^\top R=0,
\qquad
R_{ij}\leq0\quad(i\neq j).
\label{eq:balanced}
\end{equation}

The first condition expresses the balance between incoming and outgoing flows at each node and ensures that the uniform state is preserved by the redistribution mechanism. The second expresses the conservation of the total load during the commanded transfers. The third reflects the non-negativity of the transfer rates.

Adding this feedback mechanism to the physical dynamics described by equation~\eqref{eq:physical}, we obtain the complete dynamical model:
\begin{equation}
\begin{aligned}
\dot{\rho}(t)
={}&s_0\mathbf{1}-\mu(\rho(t))
-gL_0\rho(t)\\
&-\eta R\rho(t-\tau)+\xi(t).
\end{aligned}
\label{eq:fullmodel}
\end{equation}

This equation explicitly incorporates the two redistribution mechanisms acting within the network. The term $gL_0\rho(t)$ describes instantaneous physical exchanges determined by the topology of the undirected network, whereas the term $\eta R\rho(t-\tau)$ describes the directed, delayed redistribution decided by the controller.

These two operators may have different spectral structures. In particular, the physical Laplacian $L_0$ and the directed Laplacian $R$ do not necessarily commute. This possibility is precisely what gives rise to the modal coupling investigated in the remainder of this work.

We assume that the graph associated with $R$ is strongly connected. Under this assumption, $R$ has a simple zero eigenvalue, while all its other eigenvalues have strictly positive real parts (Gershgorin's theorem combined with strong connectivity; see, e.g., \cite{olfati2004}).

\subsection{Uniform Equilibrium and Saturating Service Law}

We consider a saturating local service law of the form
\[
\mu(\rho_i)=
\frac{\mu^{\max}\rho_i}{K+\rho_i},
\]
where $\mu^{\max}>0$ represents the maximum service rate and $K>0$ is a characteristic saturation parameter.

In the absence of stochastic fluctuations, we seek a spatially uniform equilibrium:
\[
\rho^*=\rho_0\mathbf{1}.
\]

The properties of the two Laplacians give
\[
L_0\mathbf{1}=0,
\qquad
R\mathbf{1}=0.
\]

Consequently, neither physical diffusion nor the commanded redistribution mechanism contributes to the balance at the uniform equilibrium. Substituting $\rho(t)=\rho^*$ into equation~\eqref{eq:fullmodel}, we obtain the equilibrium condition
\[
s_0\mathbf{1}-\mu(\rho_0)\mathbf{1}=0,
\]
or equivalently,
\[
s_0=\mu(\rho_0)
=\frac{\mu^{\max}\rho_0}{K+\rho_0}.
\]

The uniform equilibrium is therefore given by
\begin{equation}
\rho_0=\frac{Ks_0}{\mu^{\max}-s_0},
\qquad 0<s_0<\mu^{\max}.
\label{eq:equilibrium}
\end{equation}

The condition $s_0<\mu^{\max}$ ensures the existence of a finite equilibrium.

\subsection{Linearization Around the Uniform Equilibrium}

To investigate the stability of this equilibrium, we consider small perturbations around the uniform state:
\[
\rho(t)=\rho_0\mathbf{1}+\varphi(t),
\]
where $\varphi(t)$ represents the vector of load deviations from equilibrium.

Expanding the service term to first order around $\rho_0$, we obtain
\[
\mu(\rho(t))
\simeq
\mu(\rho_0)\mathbf{1}
+\mu'(\rho_0)\varphi(t).
\]

We introduce the parameter
\[
\chi=\mu'(\rho_0).
\]

For the saturating service law considered here,
\begin{equation}
\chi
=
\frac{\mu^{\max}K}{(K+\rho_0)^2}
=
\frac{(\mu^{\max}-s_0)^2}
{K\mu^{\max}}>0.
\label{eq:chi}
\end{equation}

Using the equilibrium condition~\eqref{eq:equilibrium}, the constant terms cancel. The linearized model becomes
\[
\dot{\varphi}(t)
=
-\chi\varphi(t)
-gL_0\varphi(t)
-\eta R\varphi(t-\tau)
+\xi(t).
\]

Combining the instantaneous terms, we finally obtain
\begin{equation}
\dot{\varphi}(t)
=
-(\chi I+gL_0)\varphi(t)
-\eta R\varphi(t-\tau)
+\xi(t).
\label{eq:linearstochastic}
\end{equation}

For the deterministic stability analysis, we consider the associated homogeneous system, obtained by setting $\xi(t)=0$:
\begin{equation}
\dot{\varphi}(t)
=
-(\chi I+gL_0)\varphi(t)
-\eta R\varphi(t-\tau).
\label{eq:model}
\end{equation}

This linear delay differential equation provides the starting point for the spectral analysis developed in the following sections.

When stochastic fluctuations are taken into account, the term $\xi(t)$ is retained and enters the analysis of the spectra and fluctuations near the instability threshold.

\subsection{Load Conservation and the Perturbation Space}

Both redistribution mechanisms preserve the total load, since
\[
\mathbf{1}^\top L_0=0,
\qquad
\mathbf{1}^\top R=0.
\]

The local service term, however, also acts on the uniform mode. Summing the components of the linearized equation~\eqref{eq:linearstochastic}, we obtain
\[
\frac{\mathrm d}{\mathrm dt}
\mathbf{1}^\top\varphi(t)
=
-\chi\mathbf{1}^\top\varphi(t)
+\mathbf{1}^\top\xi(t).
\]

In the deterministic case, the sum of the perturbations therefore satisfies
\[
\frac{\mathrm d}{\mathrm dt}
\mathbf{1}^\top\varphi(t)
=
-\chi\mathbf{1}^\top\varphi(t).
\]

The uniform mode is thus damped at a relaxation rate $\chi$. The stability question associated with physical and commanded redistribution concerns perturbations with zero total sum, belonging to the space
\[
H_0=
\left\{
x\in\mathbb{R}^N:
\mathbf{1}^\top x=0
\right\}.
\]

For a connected physical graph, the restriction of $L_0$ to this space is positive definite. Likewise, under the assumption that the directed graph is strongly connected and balanced, the restriction of $R$ to $H_0$ has eigenvalues with strictly positive real parts.

Finally, we consider conservative noise acting on the physical edges, of the form
\[
\xi(t)=B\eta_e(t),
\]
where $\eta_e(t)$ denotes the noise associated with the edge flows. Its covariance is assumed to satisfy
\[
\left\langle
\eta_e(t)\eta_e(t')^\top
\right\rangle
=
2\Theta\,\delta(t-t'),
\]
where $\Theta$ is positive definite. The covariance of the noise acting on the nodes is then
\[
D=B\Theta B^\top.
\]

Since
\[
D\mathbf{1}=0,
\]
the noise also preserves the total load. For a connected graph, $D$ is positive definite on $H_0$.

This property makes it possible to formulate the stochastic fluctuation analysis in the same perturbation space used for the deterministic stability analysis.

\subsection{Fourier Convention}
$x(\omega)=\int\mathrm{d}t\,\ee^{-\ii\omega t}x(t)$, so that $\partial_t\to\ii\omega$ and $x(t-\tau)\to\ee^{-\ii\omega\tau}x(\omega)$.

\section{Determinant factorization for negligible instantaneous diffusion}\label{sec:red}
For $g=0$, \eqref{eq:model} becomes $\dot\varphi=-\chi\varphi-\eta R\varphi(t-\tau)$: the instantaneous part is a multiple of the identity, which commutes with $R$.

\begin{proposition}[Characteristic factorization]\label{prop:fact}
Let $\lambda_1,\dots,\lambda_{N-1}$ be the eigenvalues of $R|_{H_0}$ (with multiplicity). The characteristic determinant (a transcendental function of $z$) of \eqref{eq:model} on $H_0$ for $g=0$ is
\[
\prod_{j=1}^{N-1}\big(z+\chi+\eta\lambda_j\,\ee^{-z\tau}\big).
\]
This holds even if $R$ is not diagonalizable.
\end{proposition}
\begin{proof}
By the Schur decomposition, there exists a unitary matrix $Q$ such that $Q^*RQ=T$ is upper triangular, with diagonal $(\lambda_j)$ on $H_0$. Then $\det\big((z+\chi)I+\eta\,\ee^{-z\tau}R\big)=\det\big((z+\chi)I+\eta\,\ee^{-z\tau}T\big)$ is the product of the diagonal terms.
\end{proof}
\begin{remarque}[Scope]
The identity of Proposition~\ref{prop:fact} is nothing other than $\det(sI+tR)=\prod_j(s+t\lambda_j)$, valid for any square matrix. It fixes the characteristic roots, hence the thresholds; it says nothing about the transient behavior of a non-normal $R$ (pseudospectrum), which is not controlled by the $\lambda_j$ alone.
\end{remarque}

Each factor is a scalar equation with a complex coefficient. The following result is the classical form of the crossing criterion for $z+\chi+c\,\ee^{-z\tau}=0$ with $c\in\mathbb C$ \cite{cooke1986,matsunaga2008,halehuang1993,nishiguchi2016}; we state it in terms of modulus and argument because this is the form used subsequently. We write $\lambda_j=|\lambda_j|\ee^{\ii\psi_j}$, $\psi_j\in(-\pi/2,\pi/2)$, and $b_j=\eta|\lambda_j|$.

\begin{proposition}[Hopf threshold per eigenvalue]\label{prop:seuil}
The factor $j$ has purely imaginary roots for some delays if and only if $b_j>\chi$. Set $\omega_j=\sqrt{b_j^2-\chi^2}$ and $\alpha_j=\arccos(\chi/b_j)$. The root $+\ii\omega_j$ is reached at the delays $\tau_j^{+}(m)=(\pi-\alpha_j+\psi_j+2\pi m)/\omega_j$ and the root $-\ii\omega_j$ at the delays $\tau_j^{-}(m)=(\pi-\alpha_j-\psi_j+2\pi m)/\omega_j$, $m\in\{0,1,2,\dots\}$. These two families coincide only if $\psi_j=0$ (real eigenvalue): for a complex factor, the two roots are \emph{not} simultaneous. The smallest crossing delay of the factor is
\begin{equation}\label{eq:tauj}
\tau_j=\frac{\pi-\arccos(\chi/b_j)-|\psi_j|}{\sqrt{b_j^2-\chi^2}} .
\end{equation}
If $b_j\le\chi$ for all $j$, the equilibrium is stable for all $\tau\ge0$.
\end{proposition}
\begin{proof}
For $z=\ii\omega$, $\omega>0$, $\theta=\omega\tau$, the equation $\ii\omega+\chi+b_j\ee^{\ii(\psi_j-\theta)}=0$ gives, in modulus, $\omega^2+\chi^2=b_j^2$. With $\chi+\ii\omega=b_j\ee^{\ii\alpha_j}$, $\alpha_j=\arccos(\chi/b_j)\in(0,\pi/2]$, the phase requires $\psi_j-\theta\equiv\pi+\alpha_j\pmod{2\pi}$, that is, $\theta=\pi-\alpha_j+\psi_j+2\pi m$. For the root $z=-\ii\omega$ of the same factor, $\chi-\ii\omega=b_j\ee^{-\ii\alpha_j}$ and the equation becomes $b_j\ee^{-\ii\alpha_j}+b_j\ee^{\ii(\psi_j+\theta)}=0$, whence $\theta=\pi-\alpha_j-\psi_j+2\pi m$. In the real system, the conjugate eigenvalue $\bar\lambda_j$ provides the conjugate roots, so that the pair $\pm\ii\omega_j$ appears at the delay $\tau_j$. Since $\alpha_j\le\pi/2$ and $|\psi_j|<\pi/2$, the smallest positive value is $\pi-\alpha_j-|\psi_j|$. If $b_j\le\chi$, $\omega^2=b_j^2-\chi^2\le0$ has no solution $\omega>0$. There is also no root at $\omega=0$, since $\chi+\eta\lambda_j\ne0$ ($\operatorname{Re}\lambda_j>0$). For $\omega\ne0$, $|\ii\omega+\chi|>\chi\ge b_j=|\eta\lambda_j\ee^{-\ii\omega\tau}|$. No root therefore reaches the imaginary axis (including the limiting case $b_j=\chi$, where equality of the moduli is possible only at $\omega=0$); with stability at $\tau=0$ and the continuity of the roots, the equilibrium is stable for all $\tau$.
\end{proof}

\begin{proposition}[Monotonicity]\label{prop:mono}
The function $(b,|\psi|)\mapsto\tau(b,|\psi|)=\dfrac{\pi-\arccos(\chi/b)-|\psi|}{\sqrt{b^2-\chi^2}}$ is strictly decreasing in $b$ (on $b>\chi$) and in $|\psi|$.
\end{proposition}
\begin{proof}
The decrease in $|\psi|$ is immediate. In $b$, the numerator $\pi-\arccos(\chi/b)-|\psi|$ decreases (because $\arccos(\chi/b)$ increases) and remains positive, while the denominator increases.
\end{proof}
A larger modulus \emph{and} a larger argument therefore lower the threshold. If one eigenvalue dominates the others according to both criteria, it alone sets the first threshold; otherwise the first threshold is $\min_j\tau_j$ and is in general not attained by the eigenvalue of largest modulus (the example of Remark~\ref{ex:anneau}). For symmetric $R$, all $\psi_j=0$ and the threshold is set by $\lambda_{\max}$.

\begin{proposition}[Transversality and absence of restabilization]\label{prop:trans}
At each simple purely imaginary root $z=\ii\omega_j$ of a factor,
\begin{equation}\label{eq:trans}
\operatorname{Re}\frac{dz}{d\tau}=\frac{\omega_j^2}{\big|1+\tau(\chi+\ii\omega_j)\big|^2}>0 ,
\end{equation}
independently of the coefficient $\eta\lambda_j$. For $g=0$ and $\operatorname{Re}\lambda_j>0$, the equilibrium is asymptotically stable for $0\le\tau<\tau_c:=\min_j\tau_j$ and \emph{unstable for all $\tau>\tau_c$}.
\end{proposition}
\begin{proof}
For $F(z,\tau)=z+\chi+c\,\ee^{-z\tau}$ with $c=\eta\lambda_j$, $\frac{dz}{d\tau}(1-c\tau\ee^{-z\tau})=cz\ee^{-z\tau}$. At a root, $c\ee^{-z\tau}=-(z+\chi)$, whence $\frac{dz}{d\tau}=-z(z+\chi)/(1+\tau(z+\chi))$. At $z=\ii\omega$, the numerator is $\omega^2-\ii\omega\chi$; multiplying by the conjugate of the denominator, the real part of the product is $\omega^2(1+\tau\chi)-\omega\chi\,\tau\omega=\omega^2$, whence \eqref{eq:trans}. At $\tau=0$ the roots are $z=-\chi-\eta\lambda_j$, with negative real part. The roots of a delay equation of retarded type depend continuously on $\tau$, and the number of roots with positive real part can change only at the delays $\tau_j^{\pm}(m)$ of Proposition~\ref{prop:seuil}. Since every crossing goes from left to right by \eqref{eq:trans}, this number is \emph{nondecreasing} in $\tau$ (the root branches of distinct factors are analytic and independent: in the case of simultaneous crossings, their contributions, all positive, add up): there is no stability switch, and the instability persists for all $\tau>\tau_c$.
\end{proof}
Transversality is, together with the simplicity of the root, the nondegeneracy hypothesis of the Hopf theorem for delay equations \cite{hale1993}. Here simplicity is automatic: $F'(\ii\omega)=1+\tau(\chi+\ii\omega)$ has real part $1+\tau\chi>0$, so every purely imaginary root of a factor is simple; that of the product is simple as soon as the delays $\tau_j$ of two distinct factors do not coincide (a generic condition). The nature of the bifurcation requires a normal form, not treated here. For $g\neq0$, the absence of restabilization is not established: secondary crossings in the opposite direction are found numerically for $g\gtrsim0.86$, $\kappa\ge0.9$ (Section~\ref{sec:trois}); they may reduce the number of unstable roots but do not, by themselves, establish a return to stability. The above argument is specific to $g=0$.

\begin{remarque}[Case $\chi=0$]
For $\chi=0$, $\alpha_j=\pi/2$ and $\tau_j=(\pi/2-|\psi_j|)/(\eta|\lambda_j|)$: we recover the bound $\pi/(2\eta\lambda_{\max})$ of consensus with delay for symmetric $R$ \cite{olfati2004}. The term $\chi>0$ adds the correction $\arccos(\chi/b_j)$ and the bound $b_j>\chi$ below which the delay is harmless.
\end{remarque}

\begin{remarque}[Undirected Laplacian case, $g\neq0$]\label{rem:undirected}
For $R=L_0$ symmetric, the instantaneous matrix and the feedback commute; let $\nu>0$ denote an eigenvalue of $L_0$ on $H_0$. Each mode satisfies $z+\chi+g\nu+\eta\nu\ee^{-z\tau}=0$. With $a=\chi+g\nu$, $b=\eta\nu$, an imaginary pair exists if $(\eta-g)\nu>\chi$ and $\tau_c(\nu)=\arccos(-a/b)/\sqrt{b^2-a^2}$. For $\eta>g$, $\tau_c$ is strictly decreasing in $\nu$: the ratio $a/b=g/\eta+\chi/(\eta\nu)$ decreases, so $\arccos(-a/b)$ decreases; and $\omega^2=\nu^2(\eta^2-g^2)-2\chi g\nu-\chi^2$ has derivative $2\nu(\eta^2-g^2)-2\chi g>0$ because $\nu(\eta-g)>\chi$ implies $\nu(\eta^2-g^2)>\chi(\eta+g)>\chi g$. The first critical mode is that of $\nu_{\max}$. Finally, if $\eta\le g$, the condition $(\eta-g)\nu>\chi$ is impossible: no mode can cross the imaginary axis and the equilibrium is stable for all $\tau\ge0$ in this commuting case.
\end{remarque}

\begin{table}[ht]
\centering
\begin{tabular}{ccccc}
\toprule
$\lambda_j$ & $|\lambda_j|$ & $|\psi_j|$ & $\omega_j$ & $\tau_j$\\
\midrule
$2$ & 2.000 & $0^\circ$ & 0.980 & 1.809\\
$1.707\pm0.707\,\ii$ & 1.848 & $22.5^\circ$ & 0.902 & \textbf{1.548}\\
$1\pm\ii$ & 1.414 & $45^\circ$ & 0.678 & 1.581\\
$0.293\pm0.707\,\ii$ & 0.765 & $67.5^\circ$ & 0.326 & 2.889\\
\bottomrule
\end{tabular}
\caption{Example of Remark~\ref{ex:anneau}: directed ring with $N=8$ nodes, $R=I-P$ ($P$ circular permutation), $\chi=0.2$, $\eta=0.5$. The first threshold ($\tau_c=1.548$) is that of $|\lambda|=1.848$, not of the eigenvalue of largest modulus.}\label{tab:anneau}
\end{table}

\begin{remarque}[Example: directed ring]\label{ex:anneau}
For $R=I-P$ with $N$ nodes,
\[\lambda_k=1-\ee^{2\pi\ii k/N}=2\sin(\pi k/N)\,\ee^{\ii(\pi k/N-\pi/2)},\]
the modulus and the argument vary in opposite directions with $k$, and the threshold results from a compromise (Table~\ref{tab:anneau}). This matrix is normal; the example illustrates the spectral structure, not non-normality.
\end{remarque}

\section{Three-node example: the non-commuting case}\label{sec:trois}
\subsection{Construction}
The instantaneous physical graph is the chain $1-2-3$, with Laplacian $L_0=\begin{pmatrix}1&-1&0\\-1&2&-1\\0&-1&1\end{pmatrix}$ and spectrum $0,1,3$. The feedback is a directed cycle with opposite circulation, with asymmetry parameter $\kappa\in[0,1]$:
\begin{equation}\label{eq:R3}
R=\begin{pmatrix}2&-(1+\kappa)&-(1-\kappa)\\-(1-\kappa)&2&-(1+\kappa)\\-(1+\kappa)&-(1-\kappa)&2\end{pmatrix}=L_\triangle+\kappa K,\quad
K=\begin{pmatrix}0&-1&1\\1&0&-1\\-1&1&0\end{pmatrix},
\end{equation}
with $L_\triangle$ the Laplacian of the complete triangle and $K$ antisymmetric; $R\mathbf1=0$, $\mathbf1^\top R=0$. At $\kappa=1$, $R$ is a pure directed cycle of weight~2. The family has a fixed total weight (the two directions of a given pair weigh $1\pm\kappa$, with sum~2) and equal symmetric weights (symmetric part $L_\triangle$, complete triangle with unit weights): on $H_0$, the symmetric part is $3I$ and $R^{(m)}$ is normal. This family does not represent the general class of balanced directed Laplacians on three nodes. The term linking regions $1$ and $3$ represents a decision carried out through a composite physical path, not necessarily a direct link.

On $H_0$ we use the orthonormal basis $(u_1,u_2)$, with $U=[u_1\ u_2]\in\mathbb R^{3\times2}$; $L_0^{(m)}=U^\top L_0U$ and $R^{(m)}=U^\top RU$ denote the matrices of the restrictions of $L_0$ and $R$ to $H_0$ in this basis. With $u_1=(1,0,-1)^\top/\sqrt2$ and $u_2=(1,-2,1)^\top/\sqrt6$, we have $L_0u_1=u_1$, $L_0u_2=3u_2$, $L_\triangle u_i=3u_i$ on $H_0$, $Ku_1=-\sqrt3u_2$ and $Ku_2=\sqrt3u_1$, whence
\begin{equation}
L_0^{(m)}=\begin{pmatrix}1&0\\0&3\end{pmatrix},\qquad
\Rm=U^\top RU=\begin{pmatrix}3&\sqrt3\kappa\\-\sqrt3\kappa&3\end{pmatrix}.
\end{equation}
The commutator $[L_0^{(m)},\Rm]$ has off-diagonal entries $-2\sqrt3\kappa$ (both are equal: it is symmetric): nonzero for $\kappa\ne0$, so the two operators are not simultaneously diagonalizable. With $\Mz=\chi I+gL_0^{(m)}$, the modal equations are
\begin{align}
\dot q_1&=-(\chi+g)q_1-\eta\big[3q_1(t-\tau)+\sqrt3\kappa\,q_2(t-\tau)\big],\\
\dot q_2&=-(\chi+3g)q_2-\eta\big[-\sqrt3\kappa\,q_1(t-\tau)+3q_2(t-\tau)\big].
\end{align}
Since $\Rm=3I+\sqrt3\kappa J$ with $J$ antisymmetric, $\Rm$ is normal, with eigenvalues $\lambda_\pm=3\pm\ii\sqrt3\kappa$; here $J=\begin{pmatrix}0&1\\-1&0\end{pmatrix}$.

In this family, asymmetry and amplitude are linked:
\begin{equation}\label{eq:polar}
\Rm=r\,(\cos\psi\,I+\sin\psi\,J),\qquad r=\sqrt{9+3\kappa^2},\quad \tan\psi=\kappa/\sqrt3,
\end{equation}
so that the modulus $r$ (not to be confused with the load $\rho$) grows with $\kappa$. To separate the effect of the angle $\psi$ from that of the amplitude, we also study the fixed-modulus family $r=3$ (Section~\ref{sec:fixrho}).

\subsection{Instantaneous matrix at \texorpdfstring{$\tau=0$}{tau=0}}\label{sec:A0}
At $\tau=0$ the modal dynamics is governed by the matrix
\begin{equation}\label{eq:A0}
A_0=\Mz+\eta\Rm=\begin{pmatrix}\chi+g+3\eta&\beta\\-\beta&\chi+3g+3\eta\end{pmatrix},\qquad\beta=\sqrt3\,\kappa\eta .
\end{equation}
Its symmetric part $\mathrm{diag}(\chi+g+3\eta,\chi+3g+3\eta)$ is positive definite, so $x^\top A_0x>0$ for $x\neq0$ and $A_0$ is stable: the equilibrium is stable at $\tau=0$. The eigenvalues of $A_0$ are $\mu_\pm=\chi+2g+3\eta\pm\sqrt{g^2-\beta^2}$; they are real for $g>\beta$ and complex conjugate for $g<\beta$ (in Figure~\ref{fig:art2}b the value $g=\beta$ is indicated by dotted lines). For $g=0$, $A_0=\Mz+\eta\Rm$ is normal; for $g\kappa\neq0$ it is not.

\subsection{Closed-form formula for \texorpdfstring{$g=0$}{g=0}}
Propositions~\ref{prop:fact} to~\ref{prop:trans} apply with $|\lambda_\pm|=\sqrt{9+3\kappa^2}$ and $\psi=\arctan(\kappa/\sqrt3)\le\pi/6$. Setting $b=\eta\sqrt3\sqrt{3+\kappa^2}$:
\begin{equation}\label{eq:tauc}
\omega_c=\sqrt{b^2-\chi^2},\qquad
\tau_c(\kappa)=\frac{\pi-\arccos(\chi/b)-\arctan(\kappa/\sqrt3)}{\sqrt{b^2-\chi^2}}\qquad(b>\chi).
\end{equation}
\begin{corollaire}\label{cor:one}
For $g=0$, $\tau_c(\kappa)$ is strictly decreasing in $\kappa$: $b$ and $\psi$ increase with $\kappa$; Proposition~\ref{prop:mono} applies. At $\kappa=0$, $\tau_c=(\pi-\arccos(\chi/3\eta))/\sqrt{9\eta^2-\chi^2}$.
\end{corollaire}

\subsection{Characteristic equation for \texorpdfstring{$g\neq0$}{g≠0}}
With $x=z+\chi$ and $w=\ee^{-z\tau}$, the determinant of the modal system is
\begin{equation}
(x+g+3\eta w)(x+3g+3\eta w)+3\kappa^2\eta^2w^2=0,
\end{equation}
because the product of the off-diagonal elements $(\sqrt3\kappa\eta w)(-\sqrt3\kappa\eta w)=-3\kappa^2\eta^2w^2$ enters with a $+$ sign. After expansion,
\begin{equation}\label{eq:carac}
P(z,\tau)=\underbrace{(x+g)(x+3g)}_{a_0}+\underbrace{6\eta(x+2g)}_{a_1}\,w+\underbrace{3\eta^2(3+\kappa^2)}_{a_2}\,w^2=0 .
\end{equation}
For $g=0$, $P=(x+3\eta w)^2+3\kappa^2\eta^2w^2$ factorizes as $(x+\eta\lambda_+w)(x+\eta\lambda_-w)$. We have $P_x=2x+4g+6\eta w$, $P_w=6\eta(x+2g)+6\eta^2(3+\kappa^2)w$ and
\begin{equation}\label{eq:dzdtau}
\frac{dz}{d\tau}=\frac{zwP_w}{P_x-\tau wP_w}.
\end{equation}

\subsection{Semi-analytic Hopf condition}
Equation \eqref{eq:carac} is a quadratic trinomial in $w$: at $z=\ii\omega$, a crossing of the imaginary axis requires a root $w$ of modulus~1. This condition is eliminated by a resultant.

\begin{proposition}[Hopf frequencies for $g>0$]\label{prop:hopf}
Set $x=\chi+\ii\omega$, $a_0,a_1,a_2$ as in \eqref{eq:carac}, and
\begin{equation}\label{eq:resultant}
\mathcal R(\omega)=\big(a_2^2-|a_0|^2\big)^2-\big(a_2\bar a_1-a_1\bar a_0\big)\big(a_1a_2-a_0\bar a_1\big).
\end{equation}
\begin{enumerate}[label=(\roman*),leftmargin=*]
\item $\mathcal R(\omega)$ is real, and it is a monic polynomial of degree $4$ in $u=\omega^2$:
$\mathcal R=u^4+c_3u^3+c_2u^2+c_1u+c_0$, with $c_3=4(\chi^2+4\chi g-9\eta^2+5g^2)$; the complete coefficients are given in Appendix~\ref{app:coef}.
\item If $\ii\omega$ ($\omega>0$) is a root of $P(\cdot,\tau)$ for some $\tau>0$, then $\mathcal R(\omega)=0$: there are therefore at most four Hopf frequencies.
\item Conversely, let $\omega>0$ be such that $\mathcal R(\omega)=0$. \emph{Nondegenerate case} $a_1\bar a_0\neq a_2\bar a_1$: then $w_\ast=(a_2^2-|a_0|^2)/(a_1\bar a_0-a_2\bar a_1)$ is a root of $P$ and \emph{$|w_\ast|=1$}. Hence $\ii\omega$ is indeed a root of $P(\cdot,\tau)$ at the delays $\tau=(\theta+2\pi m)/\omega$, $m\ge0$, where $\ee^{-\ii\theta}=w_\ast$, $\theta\in(0,2\pi]$. \emph{Degenerate case} $a_1\bar a_0=a_2\bar a_1$: then $a_2^2=|a_0|^2$ as well (otherwise $\mathcal R\neq0$) and $Q=(\bar a_0/a_2)P$, where $Q(w)=\bar a_0w^2+\bar a_1w+a_2$ is the ``reversed'' polynomial introduced in the proof, with $|\bar a_0/a_2|=1$; $P$ and $Q$ are proportional and the elimination of $w$ by the resultant \eqref{eq:resultant} provides no information on $w$. One then solves $a_2w^2+a_1w+a_0=0$ directly and retains only the roots of modulus~1, with the same formula for the delays; a root of $\mathcal R$ may then correspond to no crossing at all.
\end{enumerate}
Apart from the degenerate case, the positive real roots of $\mathcal R$ are therefore \emph{exactly} the frequencies at which $P(\cdot,\tau)$ has a purely imaginary root for suitable delays; whether the root actually \emph{crosses} the imaginary axis, and in which direction, is settled by Proposition~\ref{prop:dir} below: the crossing is transversal at every simple root of $\mathcal R$. The first threshold is $\tau_c=\min\theta/\omega$ over these roots. For $g=0$, we are precisely in the degenerate case at $\omega_c$ (numerator and denominator of $w_\ast$ vanish): one then uses \eqref{eq:tauc}, or the direct solution of $P=0$.
\end{proposition}
\begin{proof}
Let $Q(w)=\bar a_0w^2+\bar a_1w+a_2$. Since $a_2$ is real, $Q(w)=w^2\,\overline{P(1/\bar w)}$ for $w\neq0$, so $Q(w)=w^2\,\overline{P(w)}$ if $|w|=1$: a root of $P$ of modulus~1 is a common root of $P$ and $Q$, whence the vanishing of their resultant. For two trinomials $Aw^2+Bw+C$ and $Dw^2+Ew+F$, $\mathrm{Res}=(AF-CD)^2-(AE-BD)(BF-CE)$. With $(A,B,C)=(a_2,a_1,a_0)$ and $(D,E,F)=(\bar a_0,\bar a_1,a_2)$ we have $AF-CD=a_2^2-|a_0|^2\in\mathbb R$ and, $a_2$ being real, $BF-CE=\overline{AE-BD}$. Therefore
\[
\mathcal R=\big(a_2^2-|a_0|^2\big)^2-|a_2\bar a_1-a_1\bar a_0|^2 ,
\]
which is real. Since $a_k(-\omega)=\overline{a_k(\omega)}$, $\mathcal R$ is even in $\omega$, hence a polynomial in $u=\omega^2$; the leading term comes from $|a_0|^4\sim\omega^8$ (the second term has degree $\le3$ in $u$), that is, the leading term is that of a monic polynomial of degree~4 in $u$. For (iii), if $a_1\bar a_0\ne a_2\bar a_1$ and $\mathcal R(\omega)=0$, then
\[
|w_\ast|^2=\frac{(a_2^2-|a_0|^2)^2}{|a_1\bar a_0-a_2\bar a_1|^2}=1 .
\]
Moreover, $P$ and $Q$ have a common zero (their resultant vanishes and the leading coefficient $a_2$ of $P$ is nonzero); eliminating $w^2$ in $DP-AQ=(BD-AE)w+(CD-AF)$ shows that any common zero equals $w_\ast$, hence $P(w_\ast)=0$. If $BD=AE$, the same combination gives $AF=CD$ and $Q=(D/A)P$ (degenerate case).
\end{proof}

\begin{proposition}[Direction of the crossings]\label{prop:dir}
Let $\omega>0$ be a root of $\mathcal R$ outside the degenerate case, and let $w_1,w_2$ be the roots of $a_2w^2+a_1w+a_0=0$ at $z=\ii\omega$. Assume that $|w_j|=1$ for some $j$ and that the discriminant $a_1^2-4a_0a_2$ does not vanish. Then $w_j(z)$ is analytic near $z=\ii\omega$ and, for every delay $\tau=(\theta+2\pi m)/\omega$, $m\ge0$, with $\ee^{-\ii\theta}=w_j$, such that $\tau+L_j\neq0$ (this holds automatically when $u=\omega^2$ is a simple root of $\mathcal R$, see the proof),
\begin{equation}\label{eq:dirformula}
\operatorname{Re}\frac{dz}{d\tau}\Big|_{z=\ii\omega}=\frac{\omega}{|\tau+L_j|^{2}}\,\frac{d\ln|w_j(\ii\omega)|}{d\omega},\qquad L_j=\frac{w_j'(z)}{w_j(z)}\Big|_{z=\ii\omega}.
\end{equation}
In particular, the sign of $\operatorname{Re}\,dz/d\tau$ does not depend on $m$. Moreover
\begin{equation}\label{eq:Rfactor}
\mathcal R=a_2^{4}\,(|w_1|^2-1)(|w_2|^2-1)\,|w_1\bar w_2-1|^2 ,
\end{equation}
so that, if $u=\omega^2$ is a \emph{simple} root of $\mathcal R$, then $\operatorname{Re}\,dz/d\tau\neq0$ at all the corresponding delays: the root of $P(\cdot,\tau)$ crosses the imaginary axis transversally, from left to right if $|w_j|$ increases with $\omega$ and from right to left otherwise.
\end{proposition}
\begin{proof}
Since $w_1\neq w_2$, the simple roots $w_j(z)$ of the quadratic are analytic in $z$ (implicit function theorem), and a root of $P(\cdot,\tau)$ on the branch $j$ satisfies $\ln w_j(z)=-z\tau$. Differentiating with respect to $\tau$ gives $(L_j+\tau)\,dz/d\tau=-z$, that is, $dz/d\tau=-z/(\tau+L_j)$. At $z=\ii\omega$, $\operatorname{Re}\big[-\ii\omega\,\overline{(\tau+L_j)}\big]=-\omega\operatorname{Im}L_j$, hence $\operatorname{Re}\,dz/d\tau=-\omega\operatorname{Im}L_j/|\tau+L_j|^2$. Finally $\frac{d}{d\omega}\ln w_j(\ii\omega)=\ii L_j$, whose real part is $\frac{d}{d\omega}\ln|w_j|=-\operatorname{Im}L_j$: this gives \eqref{eq:dirformula}. (The denominator vanishes only if $\tau+L_j=0$; this is excluded at a simple root of $\mathcal R$, as shown at the end of the proof.)
For \eqref{eq:Rfactor}, with $Q$ as above, $P=a_2(w-w_1)(w-w_2)$ and $Q=\bar a_0(w-1/\bar w_1)(w-1/\bar w_2)$, so that $\mathcal R=\mathrm{Res}(P,Q)=a_2^2\bar a_0^2\prod_{i,j}(w_i-1/\bar w_j)$. Since $a_0=a_2w_1w_2$, $\bar a_0^2=a_2^2(\bar w_1\bar w_2)^2$, and each $\bar w_j$ appears twice in the denominators, hence $\mathcal R=a_2^4\prod_{i,j}(w_i\bar w_j-1)=a_2^4(|w_1|^2-1)(|w_2|^2-1)\,|w_1\bar w_2-1|^2$. If $u$ is a simple root of $\mathcal R$, then, since $|w_1\bar w_2-1|\neq0$ (otherwise $w_2=1/\bar w_1=w_1$ when $|w_1|=1$) and since $|w_1|=|w_2|=1$ simultaneously would make $u$ a multiple root, exactly one modulus, say $|w_j|$, equals~1 and $\mathcal R'(u)\neq0$ forces $\frac{d}{d\omega}|w_j|\neq0$. Since $\tau$ is real, $\operatorname{Im}(\tau+L_j)=\operatorname{Im}L_j=-\frac{d}{d\omega}\ln|w_j|\neq0$, hence $\tau+L_j\neq0$: the denominator in \eqref{eq:dirformula} does not vanish, the characteristic root $z=\ii\omega$ is simple ($dz/d\tau$ is finite), and \eqref{eq:dirformula} concludes.
\end{proof}
At a multiple root of $\mathcal R$, Proposition~\ref{prop:dir} gives no information and tangency to the imaginary axis cannot be excluded. In all the parameter sets examined numerically, the positive roots of $\mathcal R$ are simple (see Section~\ref{sec:verif}).

\begin{remarque}[Status of the condition $|w_\ast|=1$]
Apart from the degenerate case, the condition $|w_\ast|=1$ follows from $\mathcal R=0$: it serves only as a numerical check (Appendix~\ref{app:num}), and the quartic gives exactly the frequencies at which a root of $P(\cdot,\tau)$ lies on the imaginary axis, not mere candidates (the crossing is transversal at simple roots, Proposition~\ref{prop:dir}). The degenerate case imposes two real conditions on the single unknown $\omega$ (the complex equality $a_1\bar a_0=a_2\bar a_1$ implies $a_2=|a_0|$ as soon as $a_1\neq0$, which is the case since $\operatorname{Re}x=\chi>0$): for fixed $(g,\kappa)$ it therefore generically occurs for no $\omega$; it is systematic at $\omega_c$ for $g=0$. Numerically, over $g\in[0.02,1]$, $\kappa\in[0,1]$, $\omega\in[0.01,6]$, the relative gap $|a_1\bar a_0-a_2\bar a_1|/(|a_1|a_2)$ remains $\ge2\cdot10^{-4}$ and becomes small only as $g\to0$. Proposition~\ref{prop:hopf} holds word for word for the fixed-modulus family of Section~\ref{sec:fixrho}, with $a_1=2\eta r\cos\psi\,(x+2g)$ and $a_2=\eta^2r^2$; only $a_2$ real and $a_0\neq0$ enter the proof.
\end{remarque}

\subsection{Verifications}\label{sec:verif}
Proposition~\ref{prop:hopf} is compared with an independent method: the Chebyshev pseudo-spectral discretization ($N=30$; the convergence in $N$ is documented in Appendix~\ref{app:num}) of the delay equation, from which the spectral abscissa is computed, and then the delay at which it vanishes by bisection. On $25$ randomly drawn pairs $(g,\kappa)$ in $[0.05,0.85]\times[0,1]$, the maximal discrepancy between the two methods is of the order of $10^{-10}$. This agreement also holds for all the values of Table~\ref{tab:tauc}. On the grid $g\in[0.02,0.60]$ (step $0.02$), $\kappa\in[0,1]$ (step $0.005$), transversality at the first threshold is verified numerically ($\min\operatorname{Re}dz/d\tau=0.13>0$), in agreement with Proposition~\ref{prop:dir}. We also checked, on $46$ pairs $(g,\kappa)$ (the six pairs of Table~\ref{tab:tauc} and Section~\ref{sec:trois} and $40$ random pairs), that formula~\eqref{eq:dzdtau} and formula~\eqref{eq:dirformula} coincide (relative discrepancy $<10^{-9}$ on $225$ crossings), that the sign of $\operatorname{Re}dz/d\tau$ equals that of $d|w_j|/d\omega$ computed by finite differences, and that all positive roots of $\mathcal R$ are simple ($\min|\mathcal R'(u)|\simeq9\cdot10^{-3}$). These two methods are local and do not constitute a proof that all roots have been found; for $g=0$, the closed-form formula~\eqref{eq:tauc} is exact. Here $\tau_c$ denotes the minimum of all critical delays; the equilibrium is stable on $[0,\tau_c)$ because it is stable at $\tau=0$ ($A_0$ stable, Section~\ref{sec:A0}) and the roots can change half-plane only by crossing the imaginary axis.\par\smallskip\noindent\emph{Secondary crossings (numerical observation).} For $g>0$, the transversality verified above concerns only the first threshold. Searching, for each $(g,\kappa)$, for all positive roots of the quartic, the roots of modulus~1 of $P(\cdot)$ in $w$ and the delays $(\theta+2\pi m)/\omega$ up to $\tau=3000$, with the direction of each crossing given by $\operatorname{Re}dz/d\tau$ (formula of Section~\ref{sec:trois}), we find crossings \emph{from right to left} ($\operatorname{Re}dz/d\tau<0$, i.e.\ $|w_j|$ decreasing with $\omega$ in \eqref{eq:dirformula}) at low frequency and high delay, from $g\simeq0.86$ onward for $\kappa\ge0.9$ (grid in $g$ with step $0.02$ on $[0.70,1.00]$, $\kappa\in\{0.5,0.8,0.9,1\}$): for example $\omega\approx0.015$, $\tau\approx204$, $\operatorname{Re}dz/d\tau\approx-3.6\cdot10^{-7}$ for $(g,\kappa)=(0.86,0.9)$, and $\omega\approx0.064$, $\tau\approx44.6$, $\operatorname{Re}dz/d\tau\approx-1.4\cdot10^{-5}$ for $(0.9,1)$ (residual $|P|\approx2\cdot10^{-13}$). These crossings occur after the first threshold and do not change $\tau_c$; they do, however, rule out any general claim of monotonic growth of the number of unstable roots for $g>0$ (Appendix~\ref{app:num}), without by themselves establishing a return to asymptotic stability. No crossing of this type is found for $0.02\le g\le0.84$ (step $0.02$, $\kappa\in\{0,0.25,0.5,0.8,0.9,1\}$) in this delay window.

\begin{figure}[ht]
\centering
\includegraphics[width=\textwidth]{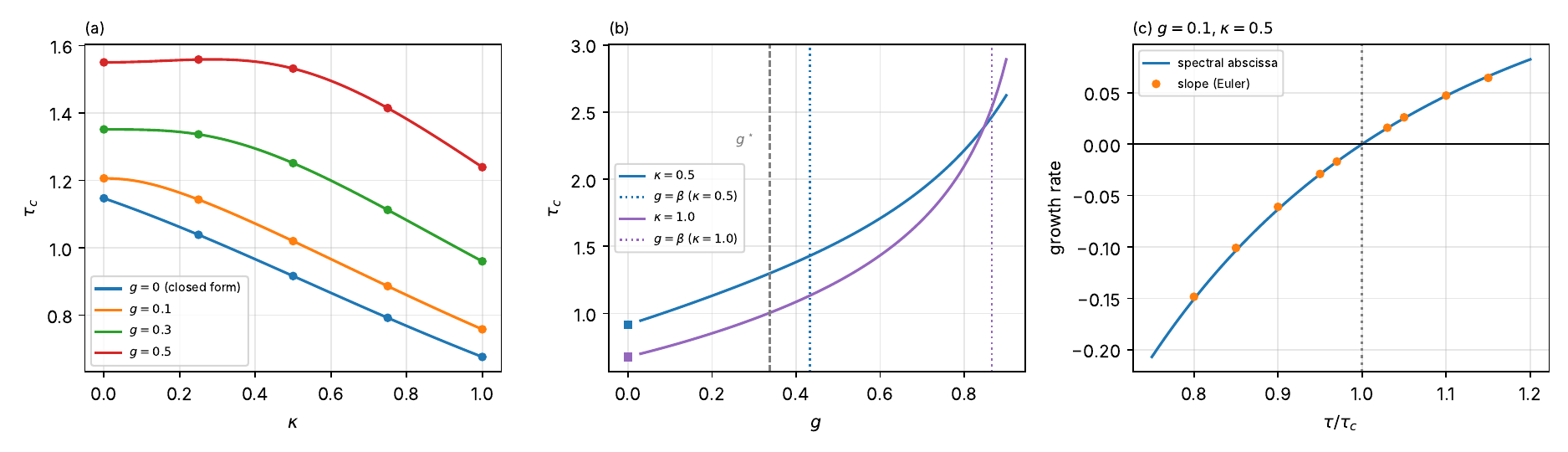}
\caption{(a) Critical delay $\tau_c(\kappa)$: curve $g=0$ (closed-form formula, with points from the table), $g=0.1$, $0.3$, $0.5$ (Proposition~\ref{prop:hopf}; points: pseudo-spectral method). (b) $\tau_c$ as a function of $g$ for $\kappa=0.5$ and $\kappa=1$; dotted lines: $g=\beta=\sqrt3\kappa\eta$ (value at which the eigenvalues of $A_0$ coalesce, Section~\ref{sec:A0}); dashed line: $g^\star$; squares: limit $g=0$. (c) Growth rate near the threshold for $g=0.1$, $\kappa=0.5$: spectral abscissa and slope of the Euler integration.}\label{fig:art2}
\end{figure}

A direct integration of the delay equation (explicit Euler scheme, step $\Delta t\simeq10^{-3}$ adjusted so that $\tau/\Delta t$ is an integer, so that the delay is exact; details in Appendix~\ref{app:num}) confirms the threshold for $g=0.1$, $\kappa=0.5$, $\tau_c=1.0195$. The measured growth rate (slope of the logarithm of the envelope) agrees with the spectral abscissa: at $\tau/\tau_c=0.9$, $0.97$, $1.03$, $1.1$, one finds respectively $-0.061$, $-0.017$, $+0.016$, $+0.047$ versus $-0.064$, $-0.017$, $+0.016$, $+0.047$. The sign, hence the threshold, is correctly reproduced; the residual discrepancy ($\le3\cdot10^{-3}$) decreases with $\Delta t$ and reflects the error of the scheme and that of the slope fit (Figure~\ref{fig:art2}c).

\begin{table}[ht]
\centering
\begin{tabular}{cccccccc}
\toprule
$\kappa$ & $\omega_c$ ($g=0$) & $\tau_c$ ($g=0$) & $g=0.1$ & $g=0.3$ & $g=0.5$ & $g=0.7$\\
\midrule
0    & 1.487 & 1.147 & 1.206 & 1.351 & 1.550 & 1.845\\
0.25 & 1.502 & 1.038 & 1.143 & 1.336 & 1.558 & 1.875\\
0.5  & 1.548 & 0.916 & 1.020 & 1.251 & 1.532 & 1.927\\
0.75 & 1.622 & 0.792 & 0.886 & 1.112 & 1.414 & 1.887\\
1    & 1.720 & 0.676 & 0.758 & 0.960 & 1.239 & 1.696\\
\bottomrule
\end{tabular}
\caption{First Hopf delay $\tau_c$, $\chi=0.2$, $\eta=0.5$. For $g=0$: closed-form formula~\eqref{eq:tauc}; for $g>0$: Proposition~\ref{prop:hopf}, confirmed by the pseudo-spectral method. The $g=0.5$ column passes through a maximum at $\kappa\approx0.29$, the $g=0.7$ column at $\kappa\approx0.56$.}\label{tab:tauc}
\end{table}

\subsection{Main result: the decrease with \texorpdfstring{$\kappa$}{kappa} is not general}
For $g=0$, the threshold decreases strictly with asymmetry (Corollary~\ref{cor:one}); Table~\ref{tab:tauc} confirms this for $g=0.1$ and $0.3$. At $g=0$, $\tau_c$ depends on $\kappa$ through $\arctan(\kappa/\sqrt3)$, hence on $|\kappa|$, with a corner at $\kappa=0$ (slope $-1/(\sqrt3\,\omega_c)\approx-0.388$). One might expect this decrease to persist for $g\neq0$. \emph{This is not the case.} The behavior near $\kappa=0$ can be computed analytically.

\begin{proposition}[Slope of $\tau_c$ at $\kappa=0$; analytical]\label{prop:local}
Let $g>0$ with $a:=\chi+g<3\eta$. Set $\xi=a/(3\eta)\in(0,1)$, $\theta=\arccos(-\xi)$, $\omega_0=\sqrt{9\eta^2-a^2}$, $\tau_0=\theta/\omega_0$. Then $\tau_c$ is an analytic function of $\varepsilon=\kappa^2$ in a neighborhood of $0$, and
\begin{equation}\label{eq:pente}
\frac{\mathrm d\tau_c}{\mathrm d(\kappa^2)}\Big|_{\kappa=0}=\frac{3\eta^2}{2g\,\omega_0^2}\,G(\xi),\qquad
G(\xi)=\Big(1+\frac{\xi\,\theta}{\sqrt{1-\xi^2}}\Big)\cos2\theta-\theta\sin2\theta .
\end{equation}
With $\xi=-\cos\theta$, $G=(1-\theta\cot\theta)\cos2\theta-\theta\sin2\theta$ for $\theta\in(\pi/2,\pi)$. The function $G$ has a unique zero $\xi^\star\simeq0.358245$ in $(0,1)$, with $G<0$ for $\xi<\xi^\star$ and $G>0$ for $\xi>\xi^\star$ (proof below). Hence $\kappa=0$ is a strict local maximum of $\tau_c(\kappa)$ if $\chi+g<a^\star\eta$ and a strict local minimum if $\chi+g>a^\star\eta$, with $a^\star=3\xi^\star\simeq1.0747$.
\end{proposition}
\begin{proof}[Proof (sketch for the expansion of the root)]
\emph{Uniqueness of the zero of $G$.} With $\xi=-\cos\theta$, $\theta\in(\pi/2,\pi)$, one has $\cot\theta\cos2\theta+\sin2\theta=\cos(2\theta-\theta)/\sin\theta=\cot\theta$, hence $G=\cos2\theta-\theta\cot\theta$. Since $\cos2\theta=2\xi^2-1$ and $\cot\theta=-\xi/\sqrt{1-\xi^2}$,
\[
G(\xi)=2\xi^2-1+\frac{\xi\arccos(-\xi)}{\sqrt{1-\xi^2}},\qquad
G'(\xi)=4\xi+\frac{\xi}{1-\xi^2}+\frac{\arccos(-\xi)}{(1-\xi^2)^{3/2}}>0\quad(0<\xi<1).
\]
Moreover $G(0^+)=-1$ and $G(\xi)\to+\infty$ as $\xi\to1^-$. By continuity and strict monotonicity, $G$ has exactly one zero $\xi^\star\in(0,1)$, $G<0$ before it and $G>0$ after it; its value $\xi^\star\simeq0.358245$ is obtained numerically. (This argument was suggested by a referee.)
\medskip

\noindent\emph{Expansion of the root.} At $\kappa=0$, \eqref{eq:carac} factorizes as $F_1F_2=0$ with $F_1=x+g+3\eta w$ and $F_2=x+3g+3\eta w$ (here $x=z+\chi$). Mode~1 is a factor of the type $z+a+b\,\ee^{-z\tau}$ with $b=3\eta$; its imaginary root $\ii\omega_0$ is reached at the delay $\tau_0=\theta/\omega_0$ ($\ee^{-\ii\theta}=-(a+\ii\omega_0)/b$). Mode~2 corresponds to $a'=\chi+3g>a$; since $a\mapsto\arccos(-a/b)/\sqrt{b^2-a^2}$ is strictly increasing, its threshold is strictly larger: the first threshold is that of mode~1, and its root is simple ($\operatorname{Re}F_1'=1+a\tau_0>0$). At this root, $F_2=F_1+2g=2g\neq0$. By the implicit function theorem, the root $z(\tau,\varepsilon)$ of \eqref{eq:carac} is analytic; differentiating $F_1F_2=-3\eta^2\varepsilon w^2$ at $\varepsilon=0$, $z_1=\partial_\varepsilon z=-3\eta^2w^2/(2g\,F_1')$ with $F_1'=1+\tau_0(a+\ii\omega_0)$. The critical delay satisfies $\operatorname{Re}z(\tau_c(\varepsilon),\varepsilon)=0$, whence $\tau_c'(0)=-\operatorname{Re}z_1/\operatorname{Re}\partial_\tau z$, with $\operatorname{Re}\partial_\tau z=\omega_0^2/|F_1'|^2$ (Proposition~\ref{prop:trans}, with $\chi$ replaced by $a$). Since $w=\ee^{-\ii\theta}$ and $\omega_0\tau_0=\theta$, $\operatorname{Re}[w^2\overline{F_1'}]=(1+a\tau_0)\cos2\theta-\theta\sin2\theta$, and $a\tau_0=\xi\theta/\sqrt{1-\xi^2}$: we obtain \eqref{eq:pente}.
\end{proof}
For $\chi=0.2$ and $\eta=0.5$, formula \eqref{eq:pente} gives $-0.9692$, $-0.0639$ and $+0.2218$ for $g=0.1$, $0.3$ and $0.5$, versus $-0.9692$, $-0.0639$, $+0.2218$ by finite difference on the full computation (Proposition~\ref{prop:hopf}, $\kappa=10^{-3}$).

\begin{remarque}[Value of $g^\star$ and scaling]
The sign-change threshold is therefore $\chi+g^\star=a^\star\eta$, that is, $g^\star=a^\star\eta-\chi\simeq0.3374$ for $\chi=0.2$ and $\eta=0.5$; a finite-difference estimate at $\kappa=0.02$ gives $0.338$, slightly biased by the choice of $\kappa$. The system is invariant under $(\chi,\eta,g,\tau)\mapsto(c\chi,c\eta,cg,\tau/c)$, and the condition involves only $(\chi+g)/\eta$: it holds for any $(\chi,\eta)$ with $\chi<a^\star\eta$ (verified for four other pairs, for example $g^\star=0.0374$ for $\chi=\eta=0.5$). If $\chi\ge a^\star\eta$, $\kappa=0$ is a local minimum for all $g>0$. The factor $1/g$ comes from the detuning $F_2-F_1=2g$ between the two modes: at $g=0$ they are resonant and the coupling splits the pair at first order in $\kappa$ (hence the corner), whereas for $g>0$ the effect is of order $\kappa^2/g$, and the sign of $\operatorname{Re}[w^2\overline{F_1'}]$ fixes that of the slope. Finally, the slope \eqref{eq:pente} diverges as $1/g$ when $g\to0$: at $g=0$ the corner mentioned above replaces the parabola, and the expansion is valid only for $\kappa^2$ small compared with a scale that tends to $0$ with $g$.
\end{remarque}

\begin{observation}[{Loss of monotonicity on $[0,1]$; numerical result}]\label{prop:nonmono}
For $\chi=0.2$ and $\eta=0.5$, $\tau_c(\kappa)$ is strictly decreasing on $[0,1]$ for $g\le0.32$ ($\kappa$ grid with step $0.005$). For $0.34\le g\le0.9$ ($\kappa$ grid with step $0.005$), it has an interior maximum, at $\kappa_{\max}\approx0.15$, $0.29$, $0.42$, $0.56$ and $0.87$ for $g=0.4$, $0.5$, $0.6$, $0.7$ and $0.9$ (values of $g$ examined; with $\kappa_{\max}\simeq0.285$ for $g=0.5$ on the grid with step $0.005$).
\end{observation}
This observation rests on Proposition~\ref{prop:hopf} and is confirmed at the values of Table~\ref{tab:tauc} by the pseudo-spectral method. For $g>0$, $\tau_c$ depends only on $\kappa^2$ ($\kappa$ enters $P$ only through $a_2$), so that $\kappa=0$ is a critical point, whose nature is fixed by Proposition~\ref{prop:local}. The asymmetry of the feedback therefore lowers the threshold as long as the instantaneous diffusion is weak, but, for stronger diffusion, it first raises it over a range of $\kappa$ before lowering it again (for $g\gtrsim0.8$, $\tau_c(1)>\tau_c(0)$). Monotonicity for $g<g^\star$ over the whole of $[0,1]$ is not proved.

\begin{remarque}
For $g\gtrsim0.9$ the first threshold is pushed to large delays ($\tau_c\approx2.9$ for $g=0.9$, $\kappa=1$), and secondary crossings in the opposite direction appear (Section~\ref{sec:verif}). The regime $g\gtrsim0.9$ is not studied here, with the exception of the following point.
\end{remarque}

\begin{proposition}[Delay-independent stability at $(g,\kappa)=(1,1)$]\label{prop:incond}
For $\chi=0.2$, $\eta=0.5$, $g=1$, $\kappa=1$, the equilibrium is asymptotically stable for all $\tau\ge0$.
\end{proposition}
\begin{proof}
(a) At $\tau=0$, $A_0$ is stable (Section~\ref{sec:A0}). (b) At $\omega=0$, $P(0)$ equals $\det A_0=(\chi+g+3\eta)(\chi+3g+3\eta)+\beta^2>0$: there is no zero root. (c) For these parameters, $\mathcal R(u)=u^4+\tfrac{359}{25}u^3+\tfrac{33271}{625}u^2-\tfrac{180531}{15625}u+\tfrac{889056}{390625}$ (Appendix~\ref{app:coef}). The quadratic part $\tfrac{33271}{625}u^2-\tfrac{180531}{15625}u+\tfrac{889056}{390625}$ has a negative discriminant ($=-\tfrac{85727686743}{244140625}\simeq-351.1$), hence is positive for all $u$, and the terms $u^4+\tfrac{359}{25}u^3$ are positive for $u>0$: $\mathcal R(u)>0$ on $(0,+\infty)$, so $\mathcal R$ has no positive root. (A Sturm count in exact rational arithmetic, Appendix~\ref{app:coef}, gives the same conclusion.) By Proposition~\ref{prop:hopf}(ii), $P(\cdot,\tau)$ has no purely imaginary root $\ii\omega$ with $\omega>0$ for any $\tau>0$, and the case $\omega<0$ follows by conjugation. (d) The roots of an equation of retarded type depend continuously on $\tau$ and do not come from infinity: without a crossing of the imaginary axis, the number of unstable roots remains equal to $0$. \qed
\end{proof}
The boundary of the delay-independent stability region is not determined; at $(g,\kappa)=(0.9,1)$, the quartic has two positive roots ($u\simeq0.0041$ and $0.6178$) and a threshold exists.

\subsection{Asymmetry at fixed modulus}\label{sec:fixrho}
In the family \eqref{eq:R3}, the modulus $r$ of \eqref{eq:polar} grows with $\kappa$; the lowering of the threshold at $g=0$ therefore comes in part from $b$ and not only from the angle. To study the effect of varying the spectral argument at fixed modulus, we fix $r=3$: $\Rm=3(\cos\psi\,I+\sin\psi\,J)$, so that $\lambda_\pm=3\ee^{\pm\ii\psi}$ ($\psi=30^\circ$ corresponds to $\kappa=1$ of the previous family in direction, but at a smaller modulus). The characteristic equation keeps the form \eqref{eq:carac} with $a_0=(x+g)(x+3g)$, $a_1=2\eta r\cos\psi\,(x+2g)$ and $a_2=\eta^2r^2$.

\begin{proposition}[Admissibility of the fixed-modulus family]\label{prop:admiss}
With $c=\cos\psi$ and $s=\sin\psi$, the routing matrix reconstructed from $R^{(m)}=r(c\,I+s\,J)$, $R\mathbf1=0$, $\mathbf1^\top R=0$, is
\[
R=\frac{r}{3}\begin{pmatrix}2c&-c-\sqrt3s&-c+\sqrt3s\\-c+\sqrt3s&2c&-c-\sqrt3s\\-c-\sqrt3s&-c+\sqrt3s&2c\end{pmatrix}
=\frac{r c}{3}L_\triangle+\frac{r s}{\sqrt3}K ,
\]
and it is a balanced directed Laplacian with positive weights ($R_{ij}\le0$ for $i\ne j$) if and only if $|\tan\psi|\le1/\sqrt3$, that is, $0\le\psi\le\pi/6$ for positive circulation.
\end{proposition}
\begin{proof}
On $H_0$, $L_\triangle=3I$ and $K=\sqrt3J$ (Section~\ref{sec:trois}), so $\frac{r c}{3}L_\triangle+\frac{r s}{\sqrt3}K$ has restriction $r(cI+sJ)$; it has zero row and column sums, hence equals $R$ (which is determined by its restriction to $H_0$). The off-diagonal terms equal $-\frac r3(c\pm\sqrt3 s)$, and $r>0$, $c>0$: $R_{ij}\le0$ is equivalent to $-c+\sqrt3|s|\le0$. \qed
\end{proof}
All comparisons interpreted as routing configurations are therefore restricted to $0\le\psi\le30^\circ$. Varying $\psi$ at fixed $r$ changes both the circulation ($r\sin\psi$) and the symmetric part ($\operatorname{Re}\lambda=r\cos\psi$): it is not a variation of the asymmetry alone.

\begin{table}[ht]
\centering
\begin{tabular}{ccccc}
\toprule
$\psi$ & $0^\circ$ & $10^\circ$ & $20^\circ$ & $30^\circ$\\
\midrule
$g=0$   & 1.147 & 1.029 & 0.912 & 0.794\\
$g=0.1$ & 1.206 & 1.139 & 1.026 & 0.908\\
$g=0.3$ & 1.351 & 1.353 & 1.298 & 1.201\\
$g=0.5$ & 1.550 & 1.598 & 1.660 & 1.654\\
$g=0.7$ & 1.845 & 1.946 & 2.242 & 2.656\\
\bottomrule
\end{tabular}
\caption{First Hopf delay $\tau_c$ at fixed modulus $r=3$, over the admissible range $0\le\psi\le30^\circ$, $\chi=0.2$, $\eta=0.5$. For $g=0$: closed-form formula~\eqref{eq:tauc} with $b=3\eta$; for $g>0$: adapted Proposition~\ref{prop:hopf}, confirmed by the pseudo-spectral method (maximal discrepancy $1.7\cdot10^{-10}$).}\label{tab:fixrho}
\end{table}

Table~\ref{tab:fixrho} shows that the effect of the angle $\psi$ changes sign with $g$: at $g=0$ and $0.1$ it lowers the threshold, at $g=0.3$ it slightly raises it before lowering it, at $g=0.5$ it raises it up to about $20^\circ$, and at $g=0.7$ it raises it from $1.85$ to $2.66$ over $[0^\circ,30^\circ]$. (The value $\psi=45^\circ$, which would give $3.22$ at $g=0.7$, corresponds to positive off-diagonal terms, hence to negative redistribution weights: it is a purely algebraic computation, not realizable, and is discarded here.) The same expansion as for Proposition~\ref{prop:local}, in $\varepsilon=\psi^2$ and accounting for $\cos\psi\simeq1-\varepsilon/2$, gives
\[
\frac{\mathrm d\tau_c}{\mathrm d(\psi^2)}\Big|_{0}=\frac1{\omega_0^2}\operatorname{Re}\Big[\Big(\frac X2+\frac{X^2}{2g}\Big)\overline{\big(1+\tau_0X\big)}\Big],\qquad X=a+\ii\omega_0,
\]
which vanishes at $g^\star_r\simeq0.2146$ for $\chi=0.2$, $\eta=0.5$ (verified by finite difference: $-2.2101$ and $+0.6932$ for $g=0.1$ and $0.3$). The reversal of the effect of the angle is therefore not attributable to the growth of the spectral modulus alone: it appears earlier, in $g$, at fixed modulus.

\section{Fluctuations near the threshold}\label{sec:fluct}
\subsection{Stationary spectrum of the linear delayed model}
For the linearized delayed model $\dot\varphi=-\Mz\varphi(t)-\eta\Rm\varphi(t-\tau)+\zeta(t)$ restricted to $H_0$ (modal variables $q$, $\Mz=\chi I+gL_0^{(m)}$, projected noise $\langle\zeta\zeta^\top\rangle=2D^{(m)}\delta$ with $D^{(m)}=U^\top B\Theta B^\top U$, positive definite if $\Theta>0$, Section~\ref{sec:modele}), the Martin--Siggia--Rose--Janssen--De~Dominicis action \cite{martin1973,janssen1976,dedominicis1976}, with the convention $Z=\int\ee^{-S}$ and a response field $\hat q$ integrated along the imaginary axis, is
\begin{equation}
S[q,\hat q]=\int\mathrm dt\Big[\hat q^\top\big(\partial_tq+\Mz\,q(t)+\eta\Rm\,q(t-\tau)\big)-\hat q^\top D^{(m)}\hat q\Big].
\end{equation}
The delay appears only in the linear term; the action is quadratic (Gaussian model, no vertex). The spectrum is therefore deduced directly from the Fourier transform (Wiener--Khinchin theorem): the MSRJD formalism adds nothing here, and is written only to set the framework for a nonlinear extension. The retarded propagator is $H(\ii\omega)=[\ii\omega I+\Mz+\eta\Rm\ee^{-\ii\omega\tau}]^{-1}$ and the stationary spectrum is
\begin{equation}
C(\omega)=2\,H(\ii\omega)\,D^{(m)}H(\ii\omega)^\dagger .
\end{equation}
For $\tau=0$ only, the covariance $\Sigma=\int C\,\mathrm d\omega/2\pi$ satisfies the Lyapunov equation $A_0\Sigma+\Sigma A_0^\top=2D^{(m)}$ with $A_0=\Mz+\eta\Rm$; for $\tau>0$ this equation does not apply and the variance is the spectral integral. In the diagonal case ($A_0=\mathrm{diag}(\mu_a)$), $\langle q_a^2\rangle=D^{(m)}_{aa}/\mu_a$.
Additive Gaussian noise can make loads negative; a realistic description of queues requires state-dependent noise or reflection at zero.

\subsection{Divergence at the threshold: height, variance, long-term variance}
Consider, for $g=0$ and $R$ normal (the three-node case), a mode $p_j$ with coefficient $\eta\lambda_j$, driven by noise of intensity $\tilde D_j$ ($\langle\zeta_j\zeta_j^*\rangle=2\tilde D_j\delta$). If $w_j$ is the unit eigenvector of $\Rm$ associated with $\lambda_j$, $\tilde D_j=w_j^\dagger D^{(m)}w_j$ is the projection of the modal noise covariance onto this mode; cross-correlations between modes do not enter at first order for the critical mode. The divergence requires $\tilde D_j>0$: the noise must actually excite the critical mode. In the numerical computations, $\tilde D_j=1$ fixes the noise unit (a normalization, not a physical covariance imposed by the model); the ratios presented do not depend on it. Its spectrum is $S_j(\omega)=2\tilde D_j/|F(\ii\omega)|^2$ with $F(z)=z+\chi+\eta\lambda_j\ee^{-z\tau}$, and $F'(z)=1+\tau(z+\chi)$ at a root. For $\psi_j>0$, the critical root of this factor is $-\ii\omega_c$ (Proposition~\ref{prop:seuil}: the delay $\tau_j^-$ is the smallest), and the peak of $S_j$ is at $\omega=-\operatorname{sgn}(\psi_j)\,\omega_c$; in the real variables, the two conjugate modes $\lambda_\pm$ give two symmetric peaks at $\pm\omega_c$, of equal height. The modulus $|F'|$ is the same at the two conjugate roots; we denote by $\omega_c>0$ the critical frequency.

\begin{proposition}[Fluctuations near the threshold, $g=0$]\label{prop:fluct}
For $\tau\uparrow\tau_c$ and $\delta=\tau_c-\tau$, the critical root is $z_c(\tau)\simeq\pm\ii\omega_c-\alpha$ (sign $-\operatorname{sgn}\psi_j$) with $\alpha\simeq\omega_c^2\delta/|F'|^2$, and, to first order,
\begin{align}
\text{peak height}&:\quad \max_\omega S_j\simeq\frac{2\tilde D_j}{|F'|^2\alpha^2}=\frac{2\tilde D_j|F'|^2}{\omega_c^4\,\delta^2},\\
\text{mode variance}&:\quad\langle|p_j|^2\rangle=\int\frac{\mathrm d\omega}{2\pi}S_j(\omega)\simeq\frac{\tilde D_j}{|F'|^2\alpha}=\frac{\tilde D_j}{\omega_c^2\,\delta}.
\end{align}
The power spectral density at zero frequency $S_j(0)=2\tilde D_j/|\chi+\eta\lambda_j|^2$ is independent of $\tau$ and finite.
\end{proposition}
\begin{proof}[Sketch]
By transversality~\eqref{eq:trans}, $\operatorname{Re}z_c(\tau)\simeq-\omega_c^2\delta/|F'|^2$, that is, $-\alpha$. Near the peak, with the root $+\ii\omega_c$ (the other case follows by conjugation),
\[F(\ii\omega)\simeq F'(z_c)\,(\ii\omega-z_c)=F'(z_c)\,\ii\,(\omega-\omega_c-\ii\alpha),\]
so
\[S_j\simeq\frac{2\tilde D_j}{|F'|^2\big((\omega-\omega_c)^2+\alpha^2\big)},\]
a Lorentzian of height $2\tilde D_j/(|F'|^2\alpha^2)$ and area $2\pi\tilde D_j/(|F'|^2\alpha)$; dividing the area by $2\pi$ gives $\langle|p_j|^2\rangle=\tilde D_j/(|F'|^2\alpha)$. At $\omega=0$, $\ee^{-\ii\omega\tau}=1$ and $S_j(0)$ does not depend on $\tau$.
\end{proof}
The peak height diverges as $\delta^{-2}$ and the integrated variance as $\delta^{-1}$; these two quantities must be distinguished. This is the instance, for a delay equation, of the general phenomenon of a ``noisy precursor'' of a Hopf bifurcation \cite{wiesenfeld1985}: the result is not specific to routing, but its coefficients are.

\begin{figure}[ht]
\centering
\includegraphics[width=0.85\textwidth]{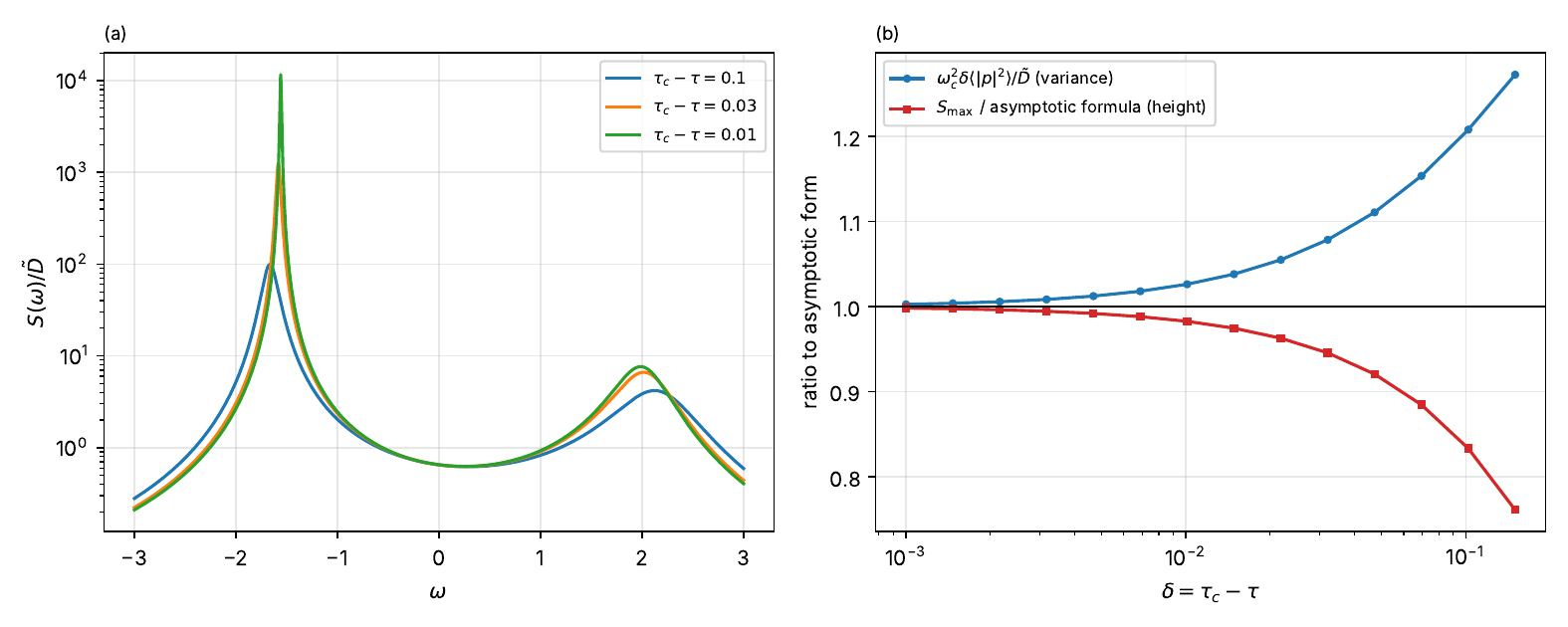}
\caption{Fluctuations of the critical mode ($g=0$, $\kappa=0.5$, $\chi=0.2$, $\eta=0.5$, $\tilde D=1$). (a) Spectrum $S(\omega)$ for three values of $\delta=\tau_c-\tau$: the peak grows, while $S(0)$ is unchanged. (b) Ratio of the variance (numerical integration of the spectrum) to its asymptotic form $\tilde D/(\omega_c^2\delta)$, and of the global maximum of the spectrum to its asymptotic form $2\tilde D|F'|^2/(\omega_c^4\delta^2)$.}\label{fig:fluct}
\end{figure}

\paragraph{Numerical verification.} For $\chi=0.2$, $\eta=0.5$, $\kappa=0.5$, $g=0$, $\tilde D=1$ (hence $\tau_c=0.9159$, $\omega_c=1.548$, $|F'|=1.847$), the spectral integral is computed by quadrature. The product $\omega_c^2\delta\langle|p|^2\rangle$ equals $1.21$, $1.07$ and $1.03$ for $\delta=0.1$, $0.03$ and $0.01$, and tends to $1$ (Figure~\ref{fig:fluct}b). The ratio of the numerical peak height to the asymptotic formula (global maximum of the spectrum) equals $0.99$ for $\delta=0.007$, $0.95$ for $\delta\simeq0.03$ and $0.84$ for $\delta=0.1$; the peak has then shifted by about $0.12$ relative to $-\omega_c$, so that its height must be sought over the whole axis and not at $\omega_c$ (where the ratio equals $0.29$). The $\delta^{-2}$ law of the peak is therefore good to $5\,\%$ for $\delta\lesssim0.03$, and the $\delta^{-1}$ law of the variance is good to $3\,\%$ for $\delta=0.01$ and to $20\,\%$ for $\delta=0.1$. The power spectral density at zero frequency remains equal to $2/|\chi+\eta\lambda|^2=0.650$ for all values of $\delta$ (Figure~\ref{fig:fluct}a). The main peak in the figure is at $\omega=-\omega_c$, consistent with $\psi>0$ for $\lambda_+$. Before the threshold the linear model remains stationary; at the threshold its variance is no longer defined in the critical mode; after the threshold the oscillations grow until a possible saturation by nonlinearities, not described here.

\subsection{Non-commuting case: biorthogonal expansion of the critical mode}
For $g>0$, $R^{(m)}$ and $M_0$ do not commute and the mode-by-mode factorization is no longer available; we start from the pencil $\mathcal A(z,\tau)=zI+M_0+\eta R^{(m)}\ee^{-z\tau}$. At the first threshold $(\omega_c,\tau_c)$, let $z_c=\ii\omega_c$ be a simple root, with right and left eigenvectors $v,w$ (computed numerically as the right and left singular vectors associated with the smallest singular value of $\mathcal A(z_c,\tau_c)$, normalized to $\|v\|=\|w\|=1$; under independent rescalings $v\to av$, $w\to bw$, the scalar $d$ is multiplied by $\bar b\,a$ and is therefore not invariant, whereas the root sensitivity $z_c'$, the residue $vw^\dagger/d$ and the coefficients below are invariant; with unit-norm vectors, $|d|$ does not depend on their arbitrary phases): $\mathcal A(z_c,\tau_c)v=0$, $w^\dagger\mathcal A(z_c,\tau_c)=0$. With
\[
\mathcal A_z=I-\eta\tau R^{(m)}\ee^{-z\tau},\qquad \mathcal A_\tau=-\eta zR^{(m)}\ee^{-z\tau},\qquad d=w^\dagger\mathcal A_zv\neq0 ,
\]
the sensitivity of the root is $z_c'(\tau_c)=-w^\dagger\mathcal A_\tau v/d$; we set $\gamma=\operatorname{Re}z_c'(\tau_c)>0$ (transversality at the first threshold, Section~\ref{sec:trois}). For $\delta=\tau_c-\tau\to0^+$, $z_c(\tau)\simeq\ii\omega_c-z_c'\delta$, with real part $-\gamma\delta$, and the propagator has a singular residue
\[
H(\ii\omega)\simeq\frac{v\,w^\dagger}{d\,[\ii\omega-z_c(\tau)]} .
\]
It follows that, near the peak at $+\omega_c$ (centered at $\omega_c-\delta\operatorname{Im}z_c'$ to first order),
\[
C(\omega)\simeq\frac{2\,(w^\dagger D^{(m)}w)\,vv^\dagger}{|d|^2\big[(\omega-\tilde\omega)^2+\gamma^2\delta^2\big]} ,
\qquad
\operatorname{Tr}C_{\rm peak}=\frac{2\,(w^\dagger D^{(m)}w)\,v^\dagger v}{|d|^2\gamma^2\delta^2},
\qquad
\operatorname{Tr}\Sigma_{\rm crit}=\frac{2\,(w^\dagger D^{(m)}w)\,v^\dagger v}{|d|^2\gamma\,\delta},
\]
the second variance including the two conjugate peaks $\pm\omega_c$ of the real variables. Height scaling as $\delta^{-2}$ and variance scaling as $\delta^{-1}$ are therefore preserved, under the excitation condition $w^\dagger D^{(m)}w>0$, which is ensured if $D^{(m)}$ is positive definite (Section~\ref{sec:modele}). For $g=0$, $v=w$ is the normalized eigenvector of $R^{(m)}$, $d=F'(z_c)$ and $\gamma=\omega_c^2/|F'|^2$: we recover Proposition~\ref{prop:fluct}.

\emph{Numerical verification.} For $\chi=0.2$, $\eta=0.5$, $g=0.1$, $\kappa=0.5$: $\omega_c=1.5118$, $\tau_c=1.0195$, $|d|=2.0725$, $\gamma=0.5323$ ($v,w$ normalized). With the illustrative choice $D^{(m)}=I_2$ (a normalization, not a physical covariance), $\operatorname{Tr}C_{\rm peak}\simeq1.643\,\delta^{-2}$ and $\operatorname{Tr}\Sigma_{\rm crit}\simeq0.875\,\delta^{-1}$. The numerical spectral integral of $\operatorname{Tr}C$ gives $\delta\operatorname{Tr}\Sigma=0.97$, $0.92$ and $0.90$ for $\delta=0.05$, $0.02$ and $0.01$, converging to $0.875$. This computation concerns a single parameter set.

\paragraph{Linear indicator and block averages.} For a linear indicator $y(t)=c^\top q(t)$ with power spectral density $S_{yy}(\omega)=c^\top C(\omega)c$, the long-term variance is $\sigma^2_{\mathrm{LR}}=S_{yy}(0)=2\,c^\top A_0^{-1}D^{(m)}A_0^{-\top}c$, because $\ee^{-\ii\omega\tau}=1$ at $\omega=0$: it is \emph{independent of $\tau$} and finite as long as $A_0$ is invertible, which is the case for $\chi>0$. The variance of the average of $y$ over a window of duration $B$ is
\[
\operatorname{Var}(\bar y_B)=\frac1{2\pi}\int S_{yy}(\omega)\,\mathrm{sinc}^2\!\Big(\frac{\omega B}{2}\Big)\mathrm d\omega ,
\]
which tends to $\sigma^2_{\mathrm{LR}}/B$ when $B$ is large compared with the correlation times, but whose critical-peak contribution is weighted by $\mathrm{sinc}^2(\omega_cB/2)$: at fixed $B$, it diverges as $1/(\tau_c-\tau)$ with this coefficient, unless $\omega_cB/2$ is a multiple of $\pi$, that is, unless the window is an integer multiple of the period $2\pi/\omega_c$, where the cancellation is exact at first order. For a series sampled at a finite step, the $\mathrm{sinc}^2$ kernel is replaced by the Fejér kernel and $\omega_c$ must remain below the Nyquist frequency. The limits $B\to\infty$ and $\tau\to\tau_c$ are not uniform: the expansion in $1/B$ requires $B$ large compared with the correlation time, which diverges as $1/(\omega_c^2\delta/|F'|^2)=|F'|^2/(\omega_c^2\delta)$ when $\tau\to\tau_c$. For a nonlinear indicator, these statements require an additional linearization and are not claimed.

\section{Outlook: adaptive SDN controller}\label{sec:sdn}
The delay $\tau$ of the model is an effective parameter: the correspondence with the measured delays of an SDN controller (telemetry, decision, command, rule installation) requires a physical calibration that is not carried out here. A variable or distributed delay (characteristic equation $z+\chi+\eta\lambda\,\hat h(z)=0$, with $\hat h$ the Laplace transform of the delay distribution) has a threshold different from that of a constant delay; a margin of the type $\tau_c/\tau_{p99}$ is therefore only heuristic.

Linking this model to an adaptive controller requires extracting an effective matrix $R_{\mathrm{eff}}$ from a routing policy whose path choice is discrete; this extraction is neither derived nor validated here, and it is the central hypothesis of the link. The results are therefore not predictions about a real controller. Two predictions arising from the model alone would be worth testing on a simulator: (P1) oscillation at $\omega_c$ beyond $\tau_c$; (P2) in the family studied, an effect of circulation on the threshold with no universal sign (lowering for weak instantaneous diffusion, possible raising for stronger diffusion), the criterion $\chi+g\lessgtr a^\star\eta$ being established only for this three-node family and needing to be confronted with other topologies, including unequal symmetric weights. A fallback to static weights corresponds to $\eta=0$ and is stable for all $\tau$ in this model.

\section{Limitations and open questions}
\begin{itemize}[leftmargin=*]
\item For $g\neq0$, the threshold is semi-analytic (Proposition~\ref{prop:hopf}) and the slope at $\kappa=0$ is analytic (Proposition~\ref{prop:local}); the existence and uniqueness of the first threshold and the monotonicity in $\kappa$ over the whole of $[0,1]$ for $g<g^\star$ are verified only numerically; the uniqueness of the zero $\xi^\star$ of $G$ is proved analytically (proof of Proposition~\ref{prop:local}). The absence of restabilization is established for $g=0$; for $g>0$ the argument no longer applies, since secondary crossings in the opposite direction are found numerically from $g\simeq0.86$ onward (at low frequency and high delay); these do not by themselves establish a return to stability.
\item All nontrivial results concern a three-node graph and a one-parameter family of feedbacks with equal symmetric weights, whose projected matrix is normal; the case of unequal symmetric weights (projected matrix possibly non-normal) is not treated. By scale invariance, the problem reduces to $(\chi/\eta,g/\eta,\kappa)$; only a few pairs $(\chi,\eta)$ have been tested for the criterion $\chi+g\lessgtr a^\star\eta$.
\item For $N>3$ with $g\neq0$, the instantaneous matrix and $R$ do not commute in general; the problem is matrix-valued and is not treated.
\item The biorthogonal extension of the noisy precursors (Section~\ref{sec:fluct}) is verified numerically for only one parameter set, with a normalized noise covariance $D^{(m)}=I_2$.\item The nature (super- or subcritical) of the bifurcation, amplitude saturation, finite queues and state-dependent noise are not treated.
\item The regime $g\gtrsim0.9$, where the threshold becomes very large, is not studied; delay-independent stability is proved only at the point $(g,\kappa)=(1,1)$ (Proposition~\ref{prop:incond}), without determining its boundary.
\item The model assumes a single, constant delay; the effect of a distributed or variable delay is only mentioned.
\end{itemize}

\section{Conclusion}
For a balanced directed delayed feedback with negligible instantaneous diffusion, the delay threshold is read eigenvalue by eigenvalue from its modulus and argument, decreases with each of them, is crossed transversally and without restabilization; the first threshold is in general not that of the eigenvalue of largest modulus. When instantaneous diffusion does not commute with the feedback, the threshold is computed from an explicit polynomial of degree~4 in $\omega^2$, each positive real root of which is, apart from the degenerate case, a frequency at which a characteristic root lies on the imaginary axis, crossed transversally at every simple root. In the example studied, the property ``more asymmetry, lower threshold'' persists only for weak diffusion: an expansion in $\kappa^2$ gives the slope at $\kappa=0$ and shows that it changes sign at $\chi+g=a^\star\eta$ ($a^\star\simeq1.0747$, that is, $g^\star\simeq0.3374$ in the example treated); at fixed spectral modulus, over the admissible range $\psi\le30^\circ$, the reversal of the effect of the angle occurs even earlier ($g^\star_r\simeq0.2146$) and can be strong (from $1.85$ to $2.66$ for $g=0.7$). Near the threshold, the variance of the critical mode diverges as $1/(\tau_c-\tau)$ and the peak height as $1/(\tau_c-\tau)^2$ (proved for $g=0$, extended to the non-commuting case by a biorthogonal expansion), the long-term variance remaining finite. The absence of restabilization, established for $g=0$, no longer follows from the same argument for $g\gtrsim0.86$, where secondary crossings in the opposite direction are observed numerically on a grid (without complete characterization of these crossings), and delay-independent stability is proved at the point $(g,\kappa)=(1,1)$. The priority extensions are global monotonicity in $\kappa$, the structure of the secondary crossings and the boundary of delay-independent stability for $g>0$, the case of unequal symmetric weights, the normal form of the bifurcation, the case $N>3$, and the effect of a distributed delay.

\appendix
\section{Full coefficients of the quartic \texorpdfstring{$\mathcal R$}{R}}\label{app:coef}
Setting $u=\omega^2$, the polynomial of Proposition~\ref{prop:hopf} is written $\mathcal R=u^4+c_3u^3+c_2u^2+c_1u+c_0$. With $a_0,a_1,a_2$ from \eqref{eq:carac}, $\mathcal R=(a_2^2-|a_0|^2)^2-|a_2\bar a_1-a_1\bar a_0|^2$; setting $s=\chi+2g+\ii\omega$ (so that $a_0=s^2-g^2$ and $a_1=6\eta s$), one also has the compact form
\[
\mathcal R=\big(a_2^2-|s^2-g^2|^2\big)^2-36\eta^2\Big\{|s|^2\big[(a_2-|s|^2)^2+g^4\big]+2g^2(a_2-|s|^2)\operatorname{Re}(s^2)\Big\},\quad a_2=3\eta^2(3+\kappa^2),
\]
verified numerically against the definition \eqref{eq:resultant}. The coefficients below were obtained by symbolic computation and re-derived independently in exact symbolic computation (polynomial identity in $\chi,\eta,g,\kappa$ verified for $c_1,c_2,c_3$ and, with the factorization below, for $c_0$), then compared with the polynomial fit of $\mathcal R(\sqrt u)$ (relative discrepancy $\lesssim10^{-12}$). The first two are compact:
\begin{align*}
 c_3&=4\big(\chi^2+4\chi g-9\eta^2+5g^2\big),\\
 c_0&=\big(\chi^2+4\chi g+3g^2-9\eta^2-3\kappa^2\eta^2\big)^2\\
 &\quad\times\big(\chi^2+4\chi g+3g^2+9\eta^2+3\kappa^2\eta^2-6\eta(\chi+2g)\big)\\
 &\quad\times\big(\chi^2+4\chi g+3g^2+9\eta^2+3\kappa^2\eta^2+6\eta(\chi+2g)\big).
\end{align*}
The product $c_0=\mathcal R(0)=(a_2-a_0)^2\,(a_2+a_0-a_1)(a_2+a_0+a_1)\big|_{\omega=0}$ factorizes because $a_0,a_1,a_2$ are real at $\omega=0$. The other two coefficients are:
\begin{align*}
  c_2 &= 2\Big(- 9 \eta^{4} \kappa^{4}+54 \eta^{4} \kappa^{2}- 216 \chi \eta^{2} g\\
  &\qquad - 252 \eta^{2} g^{2}- 54 \chi^{2} \eta^{2}+104 \chi g^{3}\\
  &\qquad +24 \chi^{3} g+243 \eta^{4}+3 \chi^{4}\\
  &\qquad +59 g^{4}+74 \chi^{2} g^{2}\Big).
\end{align*}
\begin{align*}
  c_1 &= 4\Big(- 36 \chi \eta^{4} g \kappa^{4}- 45 \eta^{4} g^{2} \kappa^{4}- 81 \eta^{6} \kappa^{4}\\
  &\qquad - 9 \chi^{2} \eta^{4} \kappa^{4}- 486 \eta^{6} \kappa^{2}+216 \chi \eta^{4} g \kappa^{2}\\
  &\qquad +216 \eta^{4} g^{2} \kappa^{2}+54 \chi^{2} \eta^{4} \kappa^{2}- 216 \chi^{3} \eta^{2} g\\
  &\qquad - 27 \chi^{4} \eta^{2}- 441 \eta^{2} g^{4}- 648 \chi^{2} \eta^{2} g^{2}\\
  &\qquad - 729 \eta^{6}- 864 \chi \eta^{2} g^{3}+1053 \eta^{4} g^{2}\\
  &\qquad +12 \chi^{5} g+152 \chi^{3} g^{3}+156 \chi g^{5}\\
  &\qquad +215 \chi^{2} g^{4}+243 \chi^{2} \eta^{4}+45 g^{6}\\
  &\qquad +59 \chi^{4} g^{2}+972 \chi \eta^{4} g+\chi^{6}\Big).
\end{align*}

\paragraph{Sturm certificate for Proposition~\ref{prop:incond}.} For $(\chi,\eta,g,\kappa)=(\tfrac15,\tfrac12,1,1)$, $\mathcal R(u)=u^4+\tfrac{359}{25}u^3+\tfrac{33271}{625}u^2-\tfrac{180531}{15625}u+\tfrac{889056}{390625}$. The Sturm sequence $(S_0,\dots,S_4)=(\mathcal R,\mathcal R',-\mathrm{rem}(S_0,S_1),\dots)$ (convention of \texttt{sympy.sturm}) has degrees $4,3,2,1,0$, leading coefficients $1$, $4$, $\tfrac{4819}{400}$, $-\tfrac{866979072}{23222761}$, $\tfrac{13014417534268821}{2517269721760000}$ and values at $u=0$: $\tfrac{889056}{390625}$, $-\tfrac{180531}{15625}$, $-\tfrac{3161421}{250000}$, $\tfrac{1542017088}{580569025}$, $\tfrac{13014417534268821}{2517269721760000}$. The signs at $0^+$ are therefore $(+,-,-,+,+)$, that is, $2$ variations, and at $+\infty$ $(+,+,+,-,+)$, that is, $2$ variations: the number of real roots in $(0,+\infty)$ is $2-2=0$. The same computation was reproduced in exact symbolic arithmetic.

\section{Numerical details}\label{app:num}
\paragraph{Pseudo-spectral method.} The equation $\dot x=-\Mz x(t)-\eta\Rm x(t-\tau)$ is discretized on $[-\tau,0]$ with $N+1$ Chebyshev--Gauss--Lobatto nodes; the differentiation matrix is scaled by $2/\tau$ and its first row (node $\theta=0$) is replaced by the differential equation, the delayed term being read at node $\theta=-\tau$. The eigenvalues of the resulting matrix approximate the spectrum; $\tau_c$ is the zero of the spectral abscissa (bisection, tolerance $10^{-12}$ on $\tau$). The discrepancy $|\tau_c^{(N)}-\tau_c^{\mathrm{res}}|$ with respect to the value obtained from Proposition~\ref{prop:hopf} is, for $\kappa=0.5$:
\begin{center}
\begin{tabular}{cccccc}
\toprule
$N$ & 8 & 12 & 16 & 24 & 40\\
\midrule
$g=0.1$ & $2\cdot10^{-9}$ & $6\cdot10^{-11}$ & $6\cdot10^{-11}$ & $6\cdot10^{-11}$ & $6\cdot10^{-11}$\\
$g=0.5$ & $8\cdot10^{-8}$ & $3\cdot10^{-13}$ & $5\cdot10^{-15}$ & $7\cdot10^{-15}$ & $3\cdot10^{-15}$\\
\bottomrule
\end{tabular}
\end{center}
The convergence is spectral; the plateau at $6\cdot10^{-11}$ for $g=0.1$ is the precision of the fitted quartic, not that of the discretization. The choice $N=30$ is therefore very conservative for these parameters.

\paragraph{Euler integration.} The scheme $x_{k+1}=x_k+\Delta t\,[-\Mz x_k-\eta\Rm x_{k-n_d}]$ with constant history $10^{-3}$ on $[-\tau,0]$ requires a delay that is a multiple of the step. To avoid rounding $\tau$, we choose $n_d=\mathrm{round}(\tau/\Delta t_0)$ and then $\Delta t=\tau/n_d$, which makes the delay exact and changes the step by only $\lesssim\Delta t_0/n_d$ in relative value. The growth rate is the slope of $\log\max|x|$ over windows of duration~$20$, fitted on the second half of the trajectory ($T=120$). Discrepancy with the spectral abscissa, $g=0.1$, $\kappa=0.5$ (absolute values):
\begin{center}
\begin{tabular}{ccccc}
\toprule
$\tau/\tau_c$ & abscissa & $\Delta t_0=4\cdot10^{-3}$ & $2\cdot10^{-3}$ & $10^{-3}$\\
\midrule
0.90 & $-0.0635$ & $3.8\cdot10^{-3}$ & $2.9\cdot10^{-3}$ & $2.4\cdot10^{-3}$\\
0.97 & $-0.0170$ & $1.3\cdot10^{-3}$ & $4.9\cdot10^{-4}$ & $9.4\cdot10^{-5}$\\
1.03 & $+0.0156$ & $7.9\cdot10^{-4}$ & $5.9\cdot10^{-4}$ & $3.8\cdot10^{-4}$\\
1.10 & $+0.0470$ & $1.1\cdot10^{-3}$ & $5.4\cdot10^{-4}$ & $2.3\cdot10^{-4}$\\
\bottomrule
\end{tabular}
\end{center}
The discrepancy decreases with $\Delta t_0$ (first order for $\tau/\tau_c=1.1$) but not strictly in $\Delta t$ at low growth rates, where the slope fit dominates.

\paragraph{Search for the first threshold for $g>0$ (implementation).} The polynomial $\mathcal R(\sqrt u)$, of degree~4 in $u$, is reconstructed exactly by polynomial fitting at $9$ values of $u\in[0.05,9]$; its roots are computed by \texttt{numpy.roots}. The roots $u$ with $\operatorname{Re}u>10^{-12}$ and $|\operatorname{Im}u|<10^{-5}\max(1,|u|)$ are retained; for each frequency $\omega=\sqrt u$, we form $w_\ast$ (denominator $|a_1\bar a_0-a_2\bar a_1|>10^{-14}$), check that $\big||w_\ast|-1\big|\le10^{-4}$ and $|P(w_\ast)|\le10^{-4}(1+|a_0|)$ (the first test is automatically satisfied outside the degenerate case, Proposition~\ref{prop:hopf}(iii); on $12$ pairs $(g,\kappa)$ of the grid, $\max\big||w_\ast|-1\big|=7.7\cdot10^{-11}$), then $\theta=(-\arg w_\ast)\bmod2\pi$ and $\tau=\theta/\omega$; the first threshold is the minimum of the retained $\tau$. Double roots are not treated separately (the tolerance on the imaginary part accepts them if they remain real). For small $g$, numerator and denominator of $w_\ast$ tend simultaneously to~$0$ (degenerate case at $g=0$) and the denominator test is ill-conditioned; it can be bypassed by directly solving $a_2w^2+a_1w+a_0=0$ for each retained $\omega$ and keeping only the roots of modulus~1, which is the method used for the additional checks (secondary crossings, non-commuting critical mode). The exact coefficients of Appendix~\ref{app:coef} are the reference definition of $\mathcal R$; the polynomial fit at $9$ values of $u$ is only a numerical check, and we compared it with the exact coefficients on six pairs $(g,\kappa)$ (relative discrepancy $\le3\cdot10^{-12}$). For these checks, $\mathcal R(\sqrt u)$ is reconstructed by this fit; for the search for secondary crossings, the delays $(\theta+2\pi m)/\omega$ are enumerated up to $\tau=3000$ and the direction of each crossing is given by $\operatorname{Re}dz/d\tau$ of Section~\ref{sec:trois}. This agreement between two methods measures accuracy, not exhaustiveness: it does not prove that no relevant root has been missed.

\paragraph{Numerical checks performed.} All the figures of the text were computed and cross-checked: Tables~\ref{tab:tauc} and~\ref{tab:fixrho}, the coefficients of Appendix~\ref{app:coef} (compared with the polynomial fit), the quantities of Section~\ref{sec:fluct}, the Euler integrations and the pseudo-spectral convergence. Further checks cover the secondary crossings, the Sturm certificate, the admissibility condition $\psi\le30^\circ$, the non-commuting critical mode of Section~\ref{sec:fluct} and the compact form of the resultant. For Section~\ref{sec:trois}, we also computed: the zero $\xi^\star$ of $G$ and $g^\star=a^\star\eta-\chi$; the slope \eqref{eq:pente} compared with the finite difference at $\kappa=10^{-3}$; Table~\ref{tab:fixrho} by resultant elimination and by the pseudo-spectral method; the slope at fixed modulus and $g^\star_r$; the interval $0.34\le g\le0.9$ of Observation~\ref{prop:nonmono}; and the check $|w_\ast|=1$.

\paragraph{Random tests.} The $25$ pairs $(g,\kappa)$ of Section~\ref{sec:trois} are drawn uniformly in $[0.05,0.85]\times[0,1]$ with \texttt{numpy.random.default\_rng(1)} (first draw: $g$, then $\kappa$, at each iteration). Versions used: Python~3.12.3, NumPy~2.4.4, SciPy~1.17.1.

\paragraph{Spectral quadrature.} The variances of Section~\ref{sec:fluct} are computed by \texttt{scipy.integrate.quad} on $[-200,200]$ with breakpoints at $\pm\omega_c,\pm\omega_c\pm1$, plus the tail $\int_{|\omega|>200}2/\omega^2$; for $\delta=10^{-3}$ the half-width of the Lorentzian is $\alpha\approx7\cdot10^{-4}$ and the variance/asymptotic ratio equals $1.003$.

\end{document}